%% file: main.tex
\documentclass[acmsmall,screen,nonacm]{acmart}

\AtBeginDocument{%
  }

\usepackage{paralist}
\usepackage[inline]{enumitem}
\usepackage{tikz}
\usepackage{pgf}
\usepackage{pgfplots}
\usepackage{subcaption}
\usepackage{todonotes}
\usepackage{bm}
\usepackage{graphicx}
\usepackage{algorithm}
\usepackage{algpseudocode}

\newcommand*\circled[1]{\tikz[baseline=(char.base)]{\node[shape=circle,fill,inner sep=0.5pt] (char) {\textcolor{white}{#1}};}}

\begin{document}

\title{Co-Optimizing Logic and Memory Dies for Low-Carbon 3D DNN Acceleration}

\author{Aikaterini Maria Panteleaki}
\email{aikaterinimaria.panteleaki@siu.edu}
\orcid{0009-0005-7827-8875}
\affiliation{%
  \department{School of Electrical, Computer \& Biomedical Engineering}
  \institution{Southern Illinois University Carbondale}
  \city{Carbondale}
  \state{Illinois}
  \country{USA}
}

\author{Georgios Zervakis}
\email{zervakis@ece.ntua.gr}
\orcid{0000-0001-8110-7122}
\affiliation{%
  \department{Department of Electrical \& Computer Engineering}
  \institution{National Technical University of Athens}
  \city{Athens}
  \country{Greece}
}

\author{Hussam Amrouch}
\email{amrouch@tum.de}
\orcid{0000-0002-5649-3102}
\affiliation{%
  \department{Chair of AI Processor Design, Munich Institute of Robotics and Machine Intelligence}
  \institution{Technical University of Munich}
  \city{Munich}
  \country{Germany}
}

\author{Iraklis Anagnostopoulos}
\email{iraklis.anagno@siu.edu}
\orcid{0000-0003-0985-3045}
\affiliation{%
  \department{School of Electrical, Computer \& Biomedical Engineering}
  \institution{Southern Illinois University Carbondale}
  \city{Carbondale}
  \state{Illinois}
  \country{USA}
}

\renewcommand{\shortauthors}{Panteleaki et al.}

\begin{abstract}
3D integration improves DNN accelerator performance but increases embodied carbon due to added manufacturing steps and logic--memory die area mismatch. This mismatch forces whitespace padding on the smaller die, wasting silicon and further increasing the embodied carbon of the 3D stack. To address this, the proposed carbon-efficient design framework for 3D memory-on-logic DNN accelerators co-optimizes logic and memory dies by combining (i) approximate computing and (ii) consumption-centric dataflow that derives tiles from consumer layers to reduce on-chip buffer capacity. A genetic algorithm jointly explores architecture parameters and mapping choices to minimize the Carbon-Delay Product (CDP) under 1\%–3\% accuracy degradation constraints. Evaluations across 45nm, 14nm, and 7nm technology nodes on ImageNet and ESC-50 show average inference delay reduction of 20\% (up to 45\%) and average embodied carbon reduction of 34\% (up to 86\%) compared to exact and approximation-only baselines, while consumption-centric mapping enables about $2 \times$ smaller optimal global buffers in representative cases, reducing both memory die area and 3D whitespace overhead. 
\end{abstract}


\maketitle

\input{introduction}
\input{related}
\input{methodology}
\input{evaluation}

\section{Conclusion}

In this paper, we presented a carbon-aware 3D accelerator exploration framework that jointly optimizes both logic and memory dies, which are the dominant sources of embodied carbon in 3D memory-on-logic designs. The proposed methodology combines a technology-robust approximation space with consumption-centric dataflow that reduces global buffer requirements and mitigates logic–memory die area mismatch. Using a genetic algorithm that minimizes Carbon-Delay Product (CDP), the framework identifies 3D accelerator configurations that preserve inference accuracy within 1\%–3\% degradation while reducing both delay and embodied carbon. Across ImageNet and ESC-50 workloads and three technology nodes (45nm, 14nm, and 7nm), the results show average delay reductions of 20\% (up to 45\%) and average embodied carbon gains of 34\% (up to 86\%), while also demonstrating that memory-aware mapping becomes increasingly important at advanced nodes due to limited SRAM scaling.

\begin{acks}
This work is supported by grant NSF 2324854. Any opinions, findings, and conclusions or recommendations expressed in this material are those of the authors and do not necessarily reflect the views of the National Science Foundation.
\end{acks}

\bibliographystyle{ACM-Reference-Format}
\bibliography{ref}

\end{document}

%% file: introduction.tex
\section{Introduction}

Specialized hardware accelerators offer far greater throughput and energy efficiency than general-purpose processors for Deep Neural Network (DNN) inference, making them increasingly common in resource-constrained edge devices~\cite{chen2016eyeriss}. For these accelerators, three-dimensional (3D) integration is particularly attractive. By vertically stacking dies through hybrid bonding and Through-Silicon Vias (TSVs)~\cite{jeloka2022system}, 3D designs shorten interconnect distances, increase memory bandwidth, and integrate greater compute and memory capacity within the same footprint, achieving lower latency and reduced operational power than two-dimensional (2D) counterparts~\cite{yang2022three}. However, as AI applications scale in complexity and deployment volume, their environmental impact has become a pressing concern~\cite{gupta2021chasing}, and 3D integration makes it worse. The additional fabrication steps it requires, including wafer thinning, die-to-die bonding, and advanced packaging, increase material usage, reduce yield, and raise embodied carbon substantially above the levels of functionally equivalent 2D designs~\cite{byun2024energy}. This effect is most intense at the edge, where embodied carbon from fabrication and packaging typically dominates the total footprint~\cite{gupta2021chasing,gupta2022act}. Since these emissions are fixed at fabrication, devices with short deployment cycles and frequent hardware replacement amortize them over fewer years of use, increasing their share of the total footprint~\cite{panteleaki2024carbon,gupta2022act}.

Recent research has begun exploring the trade-offs between performance and carbon footprint at the architectural level, primarily for 2D designs, demonstrating that carbon-aware optimization can significantly reduce the environmental impact of accelerators~\cite{panteleaki2024carbon,panteleaki2025late}. However, extending these approaches to 3D architectures remains challenging. The additional fabrication steps of 3D integration introduce new sources of embodied carbon that are not adequately captured by design methodologies developed for 2D systems~\cite{jeloka2022system}. As a result, optimization strategies that are effective for 2D accelerators may not directly translate to 3D designs, particularly for edge-oriented systems~\cite{byun2024energy}. This gap highlights the need for sustainability-aware design approaches that explicitly target the unique carbon challenges of 3D DNN accelerators.

A promising hardware design-level option for reducing embodied carbon in DNN accelerators is approximate computing, which leverages the inherent error resilience of deep learning models to relax arithmetic precision without significantly degrading inference accuracy~\cite{tasoulas2020weight}. Approximate multipliers within Multiply-Accumulate (MAC) units have been widely used to improve power and energy efficiency~\cite{spantidi2021positive}, but their use for reducing embodied carbon has received little attention. By replacing exact arithmetic units with carefully selected approximate counterparts, accelerator designs can reduce silicon area, fabrication complexity, and material usage, all of which directly contribute to embodied carbon. However, the carbon benefit of approximation is not uniform across technology nodes. Different approximations exhibit distinct trade-offs in area reduction, error characteristics, and robustness to technology scaling~\cite{11130323}. As a result, relying on a single type of approximation may limit achievable carbon savings, particularly in advanced technology nodes.

Beyond compute logic, memory capacity and dataflow choices play a critical role in determining both the performance and the embodied carbon of DNN accelerators. The mapping strategy decides how computations are partitioned and scheduled across processing elements (PEs), the sizes of data tiles, and the order in which data moves through the memory hierarchy, while respecting the capacity limits of on-chip memory. Many existing accelerators rely on production-centric dataflow, where each layer processes its entire input to generate complete output feature maps before the next layer begins execution~\cite{tan2024cocco}. While this approach maximizes data reuse within a layer, it often leads to large on-chip buffer requirements. Modern accelerators increasingly adopt inter-layer pipelining, grouping consecutive layers so that intermediate results remain on-chip rather than being written to external memory~\cite{gao2019tangram}. When combined with production-centric dataflow, however, inter-layer execution requires the global buffer to store multiple full intermediate tensors at the same time, significantly increasing memory capacity requirements. In 3D-integrated accelerators, this effect is amplified, as large on-chip buffers translate directly into larger memory dies, which dominate the physical footprint and embodied carbon of the system. Moreover, since SRAM no longer scales as efficiently as logic~\cite{heyman2024sram}, this dominance grows at advanced technology nodes. Dataflow design must therefore treat memory footprint as a first-class sustainability concern.

In this paper, we extend our previous work~\cite{11130323}, which reduced the embodied carbon of 3D DNN accelerators through arithmetic approximation on the logic die under layer-by-layer execution. Although~\cite{11130323} included global SRAM capacity as an architectural parameter, the memory-die area was set by static buffer sizing, since layer-by-layer execution does not require multi-layer buffering. Enabling inter-layer pipelining in this work makes memory-die area highly dependent on mapping decisions. To reduce it, we integrate consumption-centric dataflow~\cite{tan2024cocco} into our design space exploration. Unlike~\cite{tan2024cocco}, we combine this mapping strategy with approximate arithmetic and accuracy constraints, within an embodied carbon model that captures the physical coupling between stacked dies. In parallel, we extend the approximation strategy of~\cite{11130323} with multiplierless Minimally-Biased Multipliers and Mitchell's logarithmic multipliers, which boost area savings at advanced technology nodes where traditional approximate multipliers lose effectiveness. The main contributions of this work are:
\begin{inparaenum}
    \item[\circled{1}] a cross-tier embodied carbon aware framework for memory-on-logic accelerators that jointly co-optimizes logic-die area through approximation and memory-die area through workload mapping, capturing their combined impact on die-area mismatch, alignment whitespace, and embodied carbon across the 3D stack;
    \item[\circled{2}] an extended approximation design space that adds multiplierless Minimally-Biased and Mitchell's logarithmic multipliers to traditional approximate multipliers, extending logic-die area reductions across 45nm, 14nm, and 7nm nodes;
    \item[\circled{3}] the integration of consumption-centric dataflow into a genetic algorithm-based design space exploration, enabling memory-aware mapping that reduces global SRAM requirements and die-area mismatch under inter-layer pipelining; and
    \item[\circled{4}] a comprehensive evaluation across multiple DNN workloads and technology nodes, highlighting the interaction between approximation and consumption-centric dataflow in 3D accelerator design.
\end{inparaenum}

%% file: related.tex
\section{Related Work}

\textit{\textbf{Sustainability \& Carbon Footprint.}}
Many studies have highlighted the importance of sustainable hardware design for DNN accelerators. Architectural carbon-modeling frameworks enable early-stage design space exploration by estimating manufacturing-related emissions alongside performance~\cite{schneider2025introduction,gupta2022act}, and this approach has been extended to holistic co-optimization of operational and embodied carbon in domains such as extended reality~\cite{elgamal2023design} and general edge systems, where the carbon-optimal configuration depends strongly on workload, deployment time, and power source~\cite{chen2025component}. However, embodied and operational emissions are estimated on different scales and cannot be directly compared~\cite{bashir2024promise}, and since the environmental impact of edge devices is primarily dominated by embodied carbon~\cite{gupta2021chasing}, our framework considers only embodied emissions. Performance-only optimization has been shown to incur significant carbon overhead~\cite{sun2025analytical}, motivating designs that explicitly balance sustainability and performance, including for 2D systolic array DNN accelerators~\cite{panteleaki2024carbon}. More advanced modeling tools provide detailed carbon assessments for 2.5D and 3D chips incorporating technology node, yield, packaging type, and chip area~\cite{zhao20243d,sudarshan2024eco}, while other recent work pursues carbon-aware 3D design through circuit-level co-optimization of memory and compute logic using emerging nanotechnologies~\cite{grey2025quantifying}. While these works provide valuable carbon modeling methodologies, our approach combines approximate computing and consumption-centric dataflow mapping to mitigate the embodied carbon footprint of 3D DNN accelerators, offering a novel joint approach to sustainability-aware, high-performance design.

\textit{\textbf{Approximate Computing.}}
Approximate computing leverages the inherent error tolerance of DNNs, where small computational imprecisions have minimal impact on accuracy, in order to reduce energy consumption, delay, and area footprint in DNN accelerators. The works in \cite{spantidi2023perfect}, \cite{spantidi2021positive} explore the trade-offs between energy efficiency and accuracy loss when incorporating reconfigurable approximate multipliers in the accelerator logic blocks. To mitigate accuracy degradation from approximate multipliers, control variate techniques have been proposed that estimate and correct errors at runtime, enabling the use of more aggressive approximation levels~\cite{zervakis2025leveraging}. For error impact estimation, the tools presented in \cite{vaverka2020tfapprox,gong2023approxtrain, ma2022approxtorch} offer complete frameworks that evaluate the training or inference accuracy of a DNN model when incorporating approximate multipliers. While these works highlight the gains from using approximate circuits in DNN applications, they examine only 2D accelerator architectures without addressing the approximation impact on carbon emissions. Our work uniquely applies approximation in 3D DNN accelerators, as a strategy to reduce the embodied carbon footprint and address the sustainability challenges specific to 3D integrated systems.

\textit{\textbf{Dataflow and Mapping Optimization for DNN Accelerators.}}
The execution of DNN workloads on specialized DNN accelerators requires careful coordination on how computations are scheduled and data is moved throughout the memory hierarchy. Analytical frameworks such as Maestro~\cite{kwon2020maestro} and Timeloop~\cite{parashar2019timeloop} provide systematic evaluation of dataflow choices and data reuse patterns across various accelerator architectures. Tangram~\cite{gao2019tangram} enables inter-layer pipelining to reduce off-chip memory traffic for better performance and energy efficiency. The authors in~\cite{zheng2022atomic} propose atomic dataflow type that employs fine-grained DNN layer partitioning combined with dynamic programming to explore high performing mapping opportunities in multi-engine accelerators. To address memory bottlenecks, Cocco framework~\cite{tan2024cocco} introduces consumption-centric dataflow that performs feature map tiling backward, based on consumer-layers requirements, rather than forward from producers. This approach enables significantly reduced buffer size requirements during inter-layer execution. For chiplet-based accelerators particularly, the FSMA framework~\cite{lu2025fsma} jointly explores inter-layer scheduling and mapping for 2.5D systems through multi-dimensional workload partitioning, optimizing for energy delay product. While these works provide a strong foundation for performance and energy optimized designs, they do not consider how mapping decisions may affect the embodied carbon footprint, particularly in 3D architectures where memory and logic die dimensions directly impact manufacturing emissions.

\textit{\textbf{Design Space Exploration for DNN accelerators.}}
Beyond dataflow and mapping strategies, hardware parameters, such as processing element array dimensions, and buffer capacities significantly impact accelerator efficiency. Prior works have widely explored co-optimizing hardware architecture and mapping, primarily targeting timing, power, and area. In~\cite{kao2022digamma}, a genetic algorithm-based framework optimizes hardware parameters and mapping for 2D DNN accelerators, while \cite{hong2023dosa} instead employs gradient descent to navigate the unified design space. With the rise of 3D integration, DSE has expanded to multi-chiplet architectures. In~\cite{mishty2024chiplet}, both Reinforcement Learning (RL) and non-RL algorithms optimize chiplet-based LLM accelerators for performance, power, area, and cost, while \cite{cai2024gemini} focuses on 2.5D chiplet architectures for efficient DNN execution. 3DNN-Xplorer~\cite{murali20243dnn} employs ML-based DSE for heterogeneous 3D accelerators of compute-on-memory configurations, though it does not consider carbon efficiency. The evaluation framework in~\cite{byun20243d} analyzes 2D and 3D systolic arrays, with a focus on energy consumption, while~\cite{byun2024energy} extends this with sustainability analysis, assessing both operational and embodied carbon emissions. The proposed strategies in~\cite{panteleaki2025late, 11130323} create carbon-aware 2D and 3D accelerators, by leveraging approximate multipliers while maintaining acceptable accuracy levels. In particular, \cite{11130323} relies entirely on EvoApprox8b~\cite{mrazek2017evoapprox8b} multipliers, whose carbon savings shrink at advanced technology nodes. In the proposed framework, we broaden the approximation space with Minimally-Biased Multipliers and Mitchell's logarithmic multipliers to expand area savings across 45nm, 14nm, and 7nm nodes. Beyond this, although ~\cite{panteleaki2025late, 11130323} derive sustainability-oriented accelerator designs, they  do not co-optimize both logic and memory resources. Our work addresses this gap with a sustainability-aware DSE framework that co-optimizes compute and memory components in 3D DNN accelerators via approximate computing and consumption-centric dataflow mapping.

%% file: methodology.tex
\section{Methodology}

\begin{figure}[t]
    \centering
    \begin{subfigure}[b]{0.65\linewidth}
        \centering
        \includegraphics[width=\linewidth]{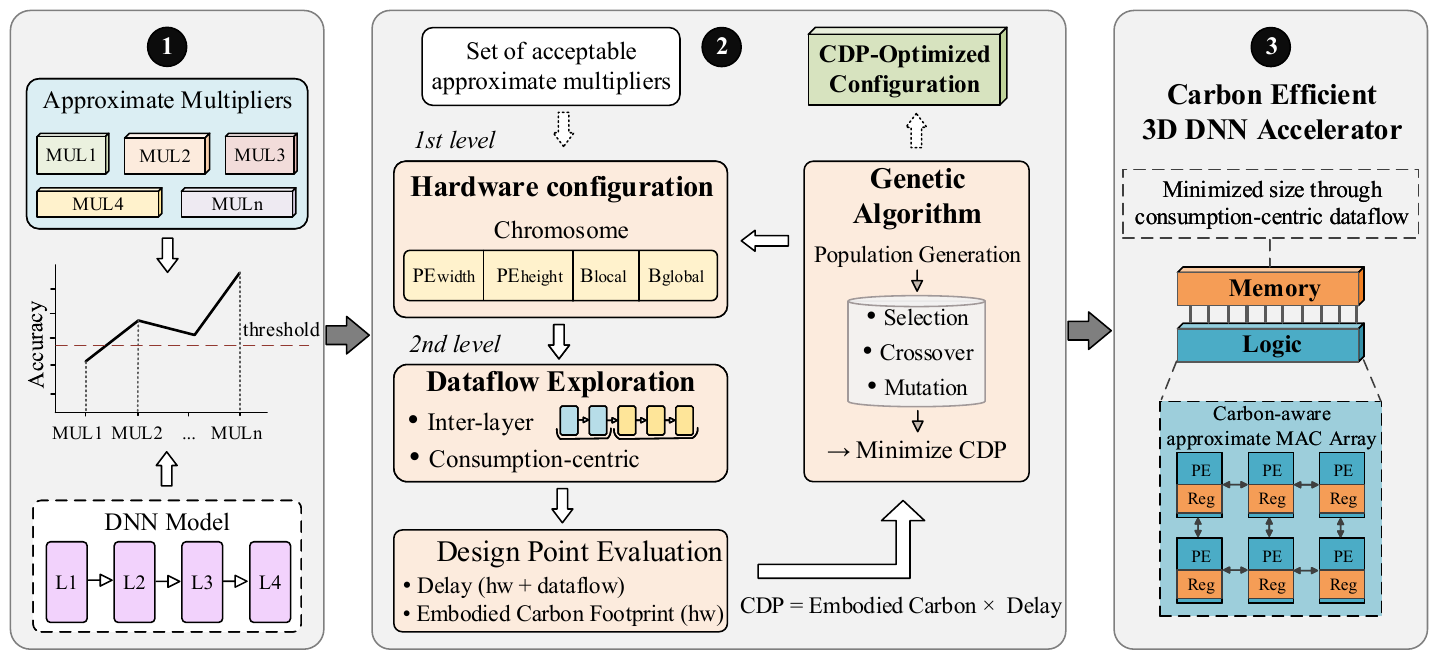}
        \caption{Overview of proposed methodology}
        \label{fig:overview}
    \end{subfigure}
    \hfill
    \begin{subfigure}[b]{0.33\linewidth}
        \centering
        \includegraphics[width=\linewidth]{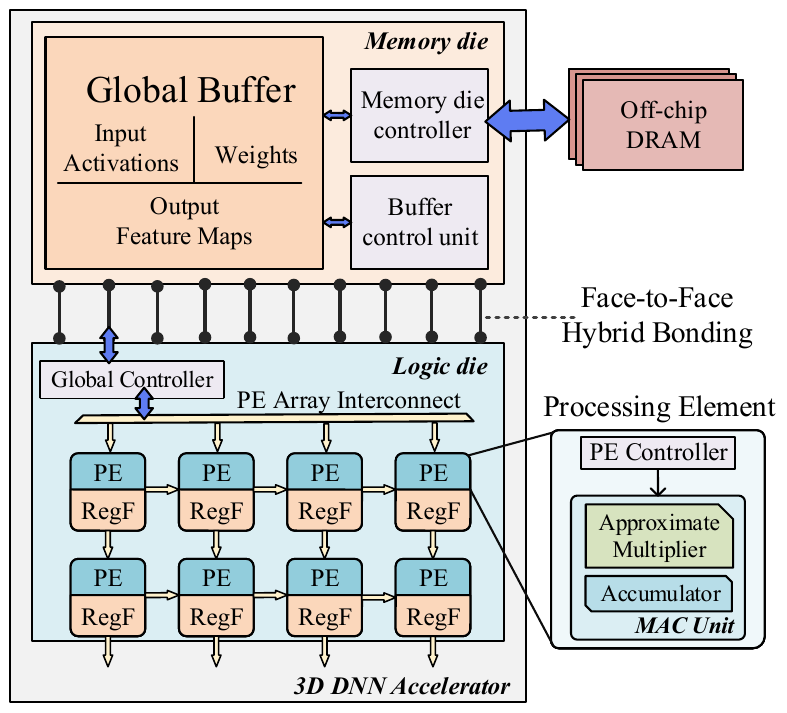}
        \caption{Accelerator architecture}
        \label{fig:accelerator}
    \end{subfigure}
    \caption{Overview of the proposed methodology and accelerator architecture.}
    \Description{Two-part diagram. Part (a) shows the framework overview. An approximate multiplier library is filtered by a DNN accuracy threshold, then a two-level design space exploration runs, where a genetic algorithm encodes PE array width, PE array height, local buffer and global buffer as a chromosome and a second level explores inter-layer consumption-centric dataflow. Each design point is scored by carbon-delay product, producing a 3D accelerator with an approximate MAC array on the logic die and a minimized global buffer on the memory die. Part (b) shows the 3D memory-on-logic accelerator, with the memory die holding the global buffer, memory-die controller and buffer control unit, connected by face-to-face hybrid bonding to the logic die holding the global controller and a mesh of processing elements. Each processing element contains a register file, a PE controller and a MAC unit with an approximate multiplier.}
    \label{fig:methodology}
\end{figure}

Figure~\ref{fig:overview} presents an overview of the proposed framework for designing carbon-efficient 3D DNN accelerators. Our approach explicitly targets the two dominant contributors to embodied carbon in 3D designs: 
\begin{inparaenum}[(i)]
    \item logic die area and
    \item memory die area.
\end{inparaenum}
Logic die carbon is reduced through the use of carefully selected arithmetic approximation, while memory die carbon is minimized through dataflow-aware mapping that limits on-chip buffer capacity. By jointly considering these two dimensions, our framework enables carbon reduction across the entire 3D stack without sacrificing computational performance or inference accuracy.

The proposed methodology consists of three main stages. First, we construct a library of approximate multiplier designs characterized by their area footprint and error behavior across multiple technology nodes (45nm, 14nm, and 7nm). Given a target DNN model, we evaluate the accuracy impact of each multiplier design and then keep only the circuits that satisfy a user-defined accuracy threshold (e.g. up to 3\% degradation). This stage provides the foundation for reducing logic die area and the associated embodied carbon, while preserving inference quality. 

Second, we perform a two-level design space exploration (DSE) that jointly optimizes hardware architecture and dataflow mapping. At the first level, a genetic algorithm explores candidate hardware configurations, each encoded by the processing element (PE) array dimensions (PE$_\text{width}$ and PE$_\text{height}$), local buffer size (B$_\text{local}$), and global SRAM capacity (B$_\text{global}$). For each hardware configuration, the second level evaluates dataflow strategies enabling inter-layer pipelining and consumption-centric mapping. This dataflow type is particularly critical for carbon efficiency as it minimizes global buffer requirements through a sophisticated tiling approach. Each design point is then evaluated for inference delay and embodied carbon footprint, with the optimization objective of minimizing the Carbon-Delay Product (CDP).

Finally, the framework produces an optimized 3D memory-on-logic accelerator in which the \emph{logic die integrates the PE array with carbon-aware approximate MAC units, while the memory die hosts a minimized global SRAM buffer}. By co-optimizing logic area through approximation and memory capacity through dataflow-aware mapping, this approach directly addresses the area mismatch problem inherent in 3D integration. Excessive buffer capacity leads to oversized memory dies and whitespace padding on the logic die, increasing wasted silicon and embodied carbon. Our framework mitigates this effect, reducing unnecessary silicon area while maintaining the performance advantages of 3D integration.

\subsection{Hardware Architecture and Embodied Carbon}\label{sec:system_models}

\subsubsection{Hardware Architecture}\label{sec:hw_model}
We adopt a DNN accelerator architecture derived from Eyeriss~\cite{chen2016eyeriss}, which features a mesh-based Processing Element (PE) array and a hierarchical on-chip memory system optimized for deep neural network workloads, illustrated in Figure~\ref{fig:accelerator}. Each PE contains a Multiply-Accumulate (MAC) unit responsible for core arithmetic operations, a local register file (RegF) that stores weights and intermediate activations, along with a lightweight PE controller. The PE array communicates with off-chip DRAM through a shared global SRAM buffer, which stores input activations, weights, and intermediate and output feature maps. All data transfers between the PEs and external memory must pass through the global buffer, as the PEs do not access DRAM directly. On the memory side, a memory-die controller manages the off-chip DRAM interface, while a separate buffer control unit manages the on-chip read and write accesses to the global buffer.

In conventional 2D accelerator designs, data moves between the PE array and the global SRAM over long on-chip wires and a Network-on-Chip (NoC), which introduces additional latency and energy overhead. In our memory-on-logic 3D integration, the logic die hosts the PE array, the global controller, and the PE interconnect, organized as a 2D mesh NoC, while the memory die integrates the global SRAM buffer, memory-die controller, and buffer control unit. The global buffer therefore sits directly above the PE array and communicates with the logic die through the vertical die-to-die interface, which transfers data, address, and control signals. Within the logic die, the NoC distributes data to the PE array and enables horizontal and vertical communication between neighboring PEs, supporting the data movements required by the Eyeriss-like row-stationary dataflow.

The global controller issues computation commands to the PE array through the NoC and generates data and control requests across the vertical die-to-die interface. Specifically, it maintains the current pipeline segment and tile indices, tracks producer--consumer dependencies between layers, and advances execution according to the memory-update schedule computed offline by the design space exploration discussed in Section~\ref{sec:ga}. Since this schedule, along with the selected tile sizes and buffer allocation, is fixed at design time, the global controller only needs to store and follow this predefined sequence, without any runtime scheduling logic, keeping its hardware footprint lightweight.

For vertical connectivity between the two dies, we adopt face-to-face hybrid bonding, which provides higher interconnect density and lower electrical resistance than traditional microbump-based approaches~\cite{wu202411}. At the package level, TSVs provide electrical connectivity between the stacked dies and the package substrate. This 3D memory-on-logic architecture provides the performance foundation for our carbon-aware optimization framework.

\subsubsection{Embodied Carbon in 3D chips}\label{sec:embodied_carbon}
The \textit{embodied carbon footprint} represents the total $\text{CO}_2$ emissions associated with a device over its entire life cycle, from design and fabrication to end-of-life disposal. However, for semiconductor-based systems, embodied carbon is primarily dominated by emissions from fabrication processes in semiconductor manufacturing facilities~\cite{gupta2022act}.
In this work, we analyze the embodied carbon footprint of 3D DNN accelerators by considering emissions from the fabrication of the logic die, memory die, as well as the bonding and packaging processes that occur in fabrication plants. To quantify the embodied carbon emissions, we base our formulation on the analytical models proposed in~\cite{byun20243d, sudarshan2024eco}, which provide fine-grained estimations for 3D-integrated circuits. Building on these models, we extend the formulation to explicitly capture the impact of memory die sizing, logic--memory area mismatch, and yield compounding effects that arise from memory-intensive accelerator designs and dataflow-driven buffer requirements.
The total embodied carbon of a 3D DNN accelerator is formulated as:
\begin{equation}
    C_{\text{embodied}} = C_{\text{die}}^{\text{logic}} + C_{\text{die}}^{\text{memory}} + C_{\text{bonding}} + C_{\text{packaging}} 
    \label{eq:emb}
\end{equation}
where:
\begin{inparaenum}[(i)]
    \item $C_{\text{die}}^{\text{logic}}$ and $C_{\text{die}}^{\text{memory}}$ represent the carbon emissions from the fabrication of the logic and memory dies accordingly;
    \item $C_{\text{bonding}}$ represents the emissions from 3D bonding techniques (e.g., hybrid bonding, microbumps); and
    \item $C_{\text{packaging}}$ represents the emissions from final chip packaging and interconnect integration.
\end{inparaenum}

For each die, the fabrication-related carbon emissions are calculated as:
\begin{equation}
    C_{\text{die}} = \text{CFPA} \times A_{\text{die}} + \text{CFPA}_{\text{Si}} \times A_{\text{wasted}} + \text{CFPA}_{\text{Si}} \times A_{\text{whitespace}}
    \label{eq:carbon_die}
\end{equation}
where:
\begin{inparaenum}[(i)]
    \item $\text{CFPA}$ represents the carbon footprint per unit area of the die;
    \item $A_{\text{die}}$ is the effective area of the manufactured chip;
    \item $\text{CFPA}_{\text{Si}}$ accounts for silicon wastage during the wafer dicing process and silicon padding used for alignment purposes;
    \item $A_{\text{wasted}}$ represents the wasted silicon area per die on a wafer, due to chip geometry and spacing constraints; and
    \item $A_{\text{whitespace}}$ accounts for possible padded silicon whitespace to correspond with the dimensions of the 3D stack. 
\end{inparaenum}

The carbon footprint per unit area (CFPA) is defined as:
\begin{equation}
    \text{CFPA} =  \frac{\text{CI}_\text{fab} \times \text{EPA} + \text{C}_\text{gas} + \text{C}_\text{material}}{\text{Y}}
    \label{eq:cfpa}
\end{equation}
where:
\begin{inparaenum}[(i)]
    \item $\text{CI}_\text{fab}$ is the carbon intensity of the fabrication facility and depends on the energy sources used in the fab;
    \item $\text{EPA}$ is the energy per unit area required for manufacturing;
    \item $\text{C}_\text{gas}$ represents the greenhouse gas emissions from fabrication;
    \item $\text{C}_\text{material}$ is the carbon cost of raw material procurement; and
    \item $\text{Y}$ represents the manufacturing yield, defined by the fraction of successfully fabricated dies.
\end{inparaenum}

Similarly, the embodied carbon associated with 3D bonding and packaging is proportional to the respective surface areas involved:
\begin{equation}
    C_{\text{bonding}} = \text{CFPA}_{\text{bonding}} \times A_{\text{die}}
    \qquad
    C_{\text{packaging}} = \text{CFPA}_{\text{packaging}} \times A_{\text{package}}
    \label{eq:bonding_packaging}
\end{equation}
where $\text{CFPA}_{\text{bonding}}$ and $\text{CFPA}_{\text{packaging}}$ define the carbon cost per unit area for bonding and packaging processes, respectively. In 3D accelerators, hybrid bonding and 3D packaging add manufacturing steps that 2D designs do not require, and each step can reduce the final yield. More specifically, the assembly process requires precise die-to-die alignment and bonding, each contributing to both carbon emissions and potential yield loss. The final 3D system yield is multiplicative, as presented in Eq.~\ref{eq:yield}, meaning that defects in any stage result in the entire system being discarded.
\begin{equation}
    \text{Y}_{\text{3D}} = \text{Y}_{\text{logic}} \times \text{Y}_{\text{memory}} \times \text{Y}_{\text{bonding}} \times \text{Y}_{\text{packaging}}
    \label{eq:yield}
\end{equation}

This multiplicative yield degradation amplifies the embodied carbon per functional 3D chip, as more dies must be fabricated to compensate for defects at every stage, from die fabrication to bonding and packaging. Consequently, reducing die area is especially valuable in 3D designs, since smaller dies both emit less carbon during fabrication and tend to achieve higher yield.

Beyond the area of each individual die, a critical sustainability challenge in 3D memory-on-logic accelerators is the area mismatch between the logic and memory dies. When the design strategy requires large global buffers to store weights and activations, the memory die area significantly exceeds the logic die area. The effect becomes more intense in newer technology nodes, as SRAM chips have reached a plateau in area scaling, contrary to logic chips that continue to reduce their area per functionality~\cite{sadaf2025enabling, heyman2024sram}. To ensure proper mechanical alignment in 3D stacking, the smaller die (typically the logic die) must be padded with additional silicon, referred to as whitespace~\cite{byun2024energy}. This whitespace provides no functionality and contributes directly to the embodied carbon through the pure silicon fabrication cost (CFPA$_{Si}$), according to Eq.~\ref{eq:carbon_die}. Therefore, sustainable 3D accelerator design requires careful consideration of this floor-planning challenge, necessitating optimization strategies that target both logic die area and memory die capacity demands. 

\subsubsection{Die Area Estimation for Embodied Carbon Modeling}

From the embodied carbon formulation introduced above, chip area emerges as the dominant factor affecting the manufacturing-related emissions of a 3D DNN accelerator. Accurate die area estimation is therefore essential for reliable carbon modeling and for capturing the impact of architectural and mapping decisions on embodied carbon.

For the memory die, which integrates the global SRAM buffer, we estimate area using CACTI~\cite{CACTI} based on the target memory capacity and technology node, extrapolating with SRAM-specific scaling trends from~\cite{sudarshan2024eco} for nodes that CACTI does not directly support. This allows consistent memory-die area evaluation across all considered technology nodes while maintaining compatibility with established modeling tools.

The logic die area is primarily determined by the Processing Element (PE) array, where each PE comprises a local buffer and a Multiply-Accumulate (MAC) unit. The local buffer is implemented as a register file and follows a similar area estimation approach to the global SRAM, relying on existing area scaling models. Our accelerator designs employ the bfloat16 representation~\cite{bfloat16}, which is widely adopted in modern edge DNN accelerators, including AMD Versal AI Edge~\cite{amd_versal_ai_edge_product_brief2024} and NVIDIA Jetson AGX Thor~\cite{nvidia_jetson_thor}. Each bfloat16 MAC unit consists of an 8-bit multiplier for mantissa multiplication (7 mantissa bits plus the hidden bit), two 8-bit adders for exponent processing, and a 24-bit integer adder (23-bit mantissa plus the hidden bit) for accumulating mantissa results. Among these components, the multiplier dominates the silicon area of the MAC unit and therefore has a disproportionate impact on logic die area and embodied carbon~\cite{zervakis2025leveraging}.

Beyond these functional blocks, both dies incur additional area from interconnect, control logic, and peripheral circuitry. This includes the central data bus and network-on-chip interconnect among PEs, together with their associated wire routing overhead, as well as the memory controller and the control logic for scheduling data movement. We account for this overhead using NeuroMeter~\cite{Tang2021}, an architecture-level area estimation methodology validated directly against the Eyeriss architecture, and scale its estimates across technology nodes using DeepScaleTool~\cite{sarangi2021deepscaletool}. To accurately model 3D memory-on-logic integration, we also account for die size mismatch between the logic and memory dies. When the areas of the two dies differ, additional whitespace silicon must be introduced on the smaller die to ensure physical alignment during stacking, as described in Section~\ref{sec:embodied_carbon}. This whitespace contributes directly to the total silicon area and associated embodied carbon. Consequently, the total area of each die is computed as the sum of its core functional-block area, interconnect and control-logic overhead, and, for the smaller of the two dies, any additional whitespace required for alignment purposes.

\subsection{Approximate Multipliers in MAC Units}\label{sec:approx_mac}

To reduce the embodied carbon footprint of 3D DNN accelerators, we employ \textit{approximate computing} as a primary mechanism for lowering the silicon area of the logic die. Within a Multiply-Accumulate (MAC) unit, multipliers dominate both area and power consumption due to their complex logic structure and high gate count~\cite{zervakis2025leveraging}. Unlike adders, multipliers require a significantly larger number of logic gates, making them ideal candidates for approximation. Importantly, DNNs exhibit high tolerance to approximation due to their inherent redundancy and statistical properties. The error resilience of DNN workloads arises from two key factors. First, the inference process relies more on relative weight distributions rather than precise numerical values, meaning that small deviations in individual operations often do not substantially alter the model's final output~\cite{tasoulas2020weight}. Second, the accumulation of multiple operations across deep architectures leads to an averaging effect, where individual approximation errors tend to cancel out rather than propagate destructively~\cite{spantidi2021positive}.

Approximate multipliers exploit DNN error tolerance by intentionally reducing arithmetic precision to simplify circuit implementations, thereby lowering silicon area and fabrication complexity. Such simplifications can be achieved through reduced partial product generation, truncated arithmetic, or alternative arithmetic formulations. To capture a broad and technology-robust approximation design space suitable for carbon-efficient accelerator design, we incorporate two complementary classes of approximate multipliers in our framework, spanning logic-simplification-based designs and multiplierless logarithmic-domain approaches. First, we adopt approximate multipliers from the EvoApprox library~\cite{mrazek2017evoapprox8b}, which provides a diverse set of designs generated via evolutionary algorithms and exposes a wide range of trade-offs between area reduction and error characteristics. These designs are particularly effective at moderate technology nodes, where logic simplification directly translates into area savings.

However, approximation strategies based solely on logic simplification become less effective at advanced technology nodes. As demonstrated in our prior work~\cite{11130323}, EvoApprox multipliers achieved 25--30\% carbon reduction at 45nm and 14nm, but their benefits diminished to approximately 15\% at 7nm due to increased interconnect overhead and reduced gate-level scaling efficiency. To address this limitation, we additionally incorporate multiplierless logarithmic-domain multipliers, that eliminate the need for a dedicated multiplier circuit, replacing multiplication with addition in the logarithmic domain and converting the result back to linear space. We use Mitchell's algorithm~\cite{mitchell1962computer} as the foundational logarithmic multiplier, and Minimally-Biased Multipliers (MBMs)~\cite{saadat2018minimally} as an evolution of this approach that introduces a constant correction term to compensate for Mitchell's inherent bias, and therefore reduce the mean error. Because these logarithmic multipliers restructure arithmetic operations rather than merely simplifying logic, they achieve up to 75\% area savings at 45nm~\cite{saadat2018minimally} and retain strong area reduction benefits even at scaled technology nodes. Combining EvoApprox and multiplierless designs therefore gives our approximation library complementary scaling behaviors across technology nodes.

We also explore variants of Mitchell's and MBM multipliers in which the adders used for the logarithmic-domain operations are themselves approximate, taken from the EvoApprox library. This nested approximation shrinks the multiplier further than replacing the multiplication alone. Since arithmetic units dominate the logic-die footprint, the extra area saved lowers embodied carbon as well.

In the proposed accelerator architecture, we replace the \textit{8-bit multipliers} responsible for \textit{mantissa multiplication} within the bfloat16 MAC unit with designs selected from the combined approximation library. To ensure that approximation-induced errors remain within acceptable bounds, we employ \textit{ApproxTrain}~\cite{gong2023approxtrain}, a framework that systematically evaluates the impact of arithmetic approximation on end-to-end DNN inference accuracy. For each target DNN model and user-defined accuracy constraint (e.g., $\leq$ 3\% degradation), ApproxTrain simulates all candidate multiplier designs and filters out those that violate the accuracy requirement. Among the remaining candidates, we select the design with the smallest silicon area for deployment across all PEs in the accelerator. Since this selection is repeated for every DNN model and technology node, each accelerator uses the smallest multiplier that its workload can tolerate, which minimizes logic-die area and embodied carbon without exceeding the accuracy budget.

\subsection{Mapping Exploration}\label{sec:dataflow}

While arithmetic approximation effectively reduces logic die area, it does not address the rapidly growing memory requirements introduced by inter-layer pipelining in 3D accelerators, where the memory die often dominates the embodied carbon footprint. As a result, after logic optimization, memory capacity becomes the primary remaining lever for further carbon reduction, motivating dataflow-level optimization.

The execution of DNN workloads on hardware accelerators requires a mapping strategy that determines how computations are partitioned, scheduled, and distributed across PEs while respecting on-chip memory constraints. Given a DNN model and a hardware configuration defined by the PE array dimensions and local and global buffer capacities, the mapping process selects the tile sizes for input activations, weights, and output feature maps, as well as the order in which these tiles are processed and transferred through the memory hierarchy. A \textit{tile} corresponds to a spatial subset of a feature map that can be processed by the PE array in a single execution step.

Mapping decisions directly affect both accelerator performance and embodied carbon. Inefficient mappings increase off-chip DRAM accesses and drive the need for larger on-chip buffers, which in 3D-integrated accelerators translate directly into larger memory dies. As detailed in Section~\ref{sec:memory}, combining inter-layer pipelining with the commonly used production-centric dataflow requires the global buffer to store full intermediate tensors, leading to oversized memory dies. In contrast, in this work we adopt the \textit{consumption-centric dataflow} that \emph{derives tile sizes from the requirements of downstream consumer layers rather than upstream producers, enabling incremental data consumption and reducing the amount of intermediate data that must be buffered on-chip}. By limiting global buffer capacity without sacrificing pipelined execution, consumption-centric dataflow serves as a key mechanism for reducing memory die area and embodied carbon in 3D DNN accelerators.

\subsubsection{Memory Challenges in Traditional Dataflow}\label{sec:memory}

Traditional DNN accelerators typically rely on \textit{production-centric dataflow}, in which tile sizes are derived forward from producer layers to consumer layers. Under this approach, each layer determines the largest output tile it can generate based on the available on-chip buffer capacity, and downstream layers adapt their input tile requirements accordingly. Within an individual layer, this strategy is effective because it maximizes data reuse from the global buffer and improves computational efficiency. However, this layer-centric optimization becomes problematic when execution extends beyond a single layer.

When multiple layers are grouped into a pipeline segment, production-centric dataflow introduces a critical memory bottleneck. Because tile sizes are selected to maximize output production at each layer, the mapping process must verify that the global buffer can store the complete intermediate feature map produced by every layer in the segment. Segment feasibility is therefore dictated by the largest intermediate tensor among all pipelined layers, which must be fully materialized and buffered before consumption. As pipeline depth increases, this requirement rapidly inflates buffer capacity demands, limiting the practicality of inter-layer pipelining under production-centric dataflow. The following example illustrates how this validation process leads to excessive buffer requirements even for moderate pipeline depths.

To illustrate the memory limitations imposed by production-centric dataflow, consider the execution of four consecutive layers from the first two residual blocks of ResNet18 in a single pipeline segment, as shown in Fig.~\ref{fig:prod}. Each of these layers is a $3 \times 3$ convolution with stride 1 and padding 1, transforming an input tensor of size $56 \times 56 \times 64$ into an output feature map of the same dimensions. Under production-centric dataflow, each layer must fully produce its output feature map before the next layer begins consumption. As a result, validating whether this pipeline segment can be executed requires checking if the on-chip global buffer can store at least one complete intermediate feature map of size $56 \times 56 \times 64$. This corresponds to $200{,}704$ elements, or approximately $392 \ \text{KB}$ when represented in bfloat16 format. If the available global buffer capacity is smaller than this requirement (e.g., 256 KB), the pipeline segment cannot be executed as intended. In such cases, the segment must either be broken into shorter pipelines or executed in a layer-by-layer fashion, both of which increase DRAM traffic and degrade performance.

For 3D memory-on-logic architectures, this creates a fundamental sustainability tradeoff. Achieving deep pipelines improves performance but requires large and carbon-intensive memory dies. Conversely, reducing buffer capacity for carbon efficiency leads to shallow pipelines that increase DRAM accesses and harm performance.

\subsubsection{Consumption-Centric Dataflow for Buffer Minimization}\label{sec:consumptionc}

To address the memory bottleneck of production-centric dataflow, we build on the \textit{consumption-centric} principle introduced by Cocco~\cite{tan2024cocco}, in which tile sizes are derived backward from consumer layer requirements rather than forward from producer output capabilities. This approach changes how buffer capacity is allocated during inter-layer pipelining. Instead of requiring the global buffer to accommodate complete intermediate feature maps, consumption-centric dataflow coordinates tile sizes across the pipeline, so that each producer generates only the minimal intermediate data necessary for its consumer to proceed with execution. Unlike~\cite{tan2024cocco}, we embed this mapping mechanism into a genetic-algorithm-based design space exploration that jointly searches the hardware architecture and arithmetic approximation, while consumption-centric mapping determines the memory-die area, and thus the embodied carbon, for each candidate configuration.

The backward tile derivation follows a recursive formula. Specifically, for a consumer layer $l_i$ that processes the output of producer layer $l_{i-1}$, with kernel size $K^{(l_i)}$ and stride $S^{(l_i)}$, the required producer output tile dimension $x^{(l_{i-1})}$ is calculated using Equation~\ref{eq:tile}.

\begin{equation}
        x^{(l_{i-1})} = K^{(l_i)} + (x^{(l_{i})} - 1) \times S^{(l_i)}
        \label{eq:tile}
\end{equation}

This backward coordination ensures that each layer produces exactly the tile size needed by its consumer, removing the need to buffer unused intermediate data. Equation~\ref{eq:tile} applies directly to every layer whose outputs depend on a local region of its input, with $K^{(l_i)}$ and $S^{(l_i)}$ reinterpreted according to each layer's own structure. For convolutional layers, $K^{(l_i)}$ and $S^{(l_i)}$ correspond to the kernel size and stride, while for pooling layers, the pooling window takes the role of the kernel $K^{(l_i)}$. Normalization and element-wise layers use $K^{(l_i)} = S^{(l_i)} = 1$, since each output depends only on the input at the same position. Depthwise convolution is supported by applying Eq.~\ref{eq:tile} independently per channel using the depthwise filter's own kernel and stride, as each output channel is computed only from its corresponding input channel. Finally, for layers with multiple consumers, such as residual connections, we compute tile requirements for each consumer and take their Least Common Multiple (LCM) to ensure that a single producer update satisfies all downstream layers, as detailed in Stage~2 below.

Attention layers require special handling. The linear projections and MLP layers surrounding attention act on each token independently and therefore also use $K^{(l_i)} = S^{(l_i)} = 1$. The attention operation itself, however, employs two operands with distinct roles. For the query operand, each output token depends only on the input at the same token position, so the relation is applied with $K^{(l_i)} = S^{(l_i)} = 1$, meaning that the required tile size never grows beyond the consumer's own tile. In contrast, the key/value operand mixes information across all tokens within the attention scope and has no such position-wise correspondence to the output token. It is therefore not tiled and is always fetched in full, since each output requires the complete key/value set of its attention scope. Classifier layers that consume the entire flattened feature map are likewise not tiled.

\begin{figure}[]
    \centering
    \begin{subfigure}[t]{0.43\textwidth}
        \centering
        \includegraphics[width=\linewidth]{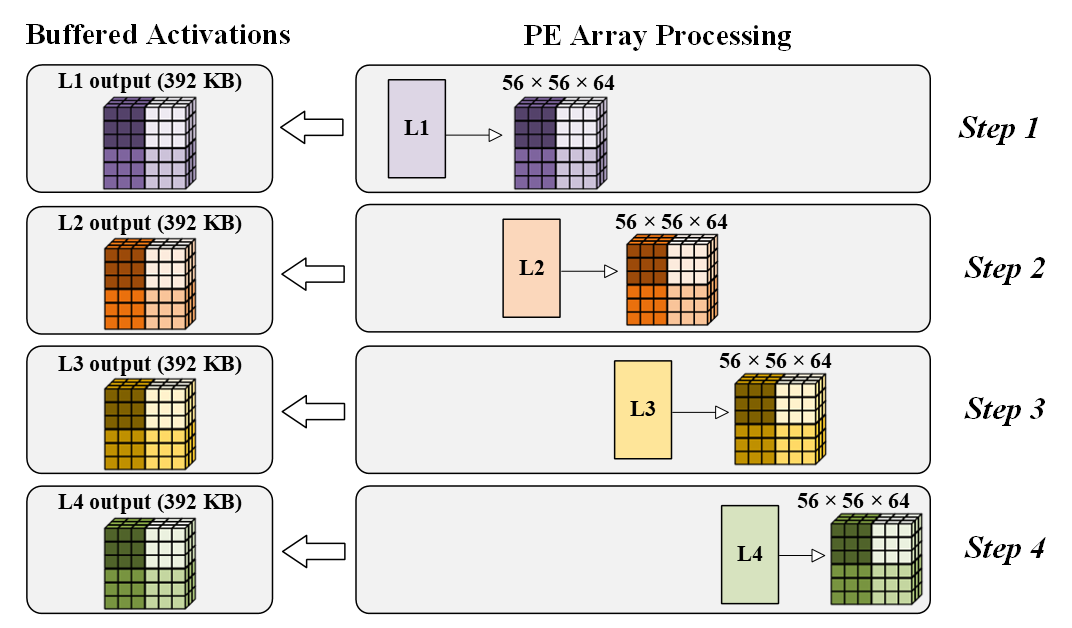}
        \caption{Production Centric}
        \label{fig:prod}
    \end{subfigure}
    \hfill
    \begin{subfigure}[t]{0.55\textwidth}
        \centering
        \includegraphics[width=\linewidth]{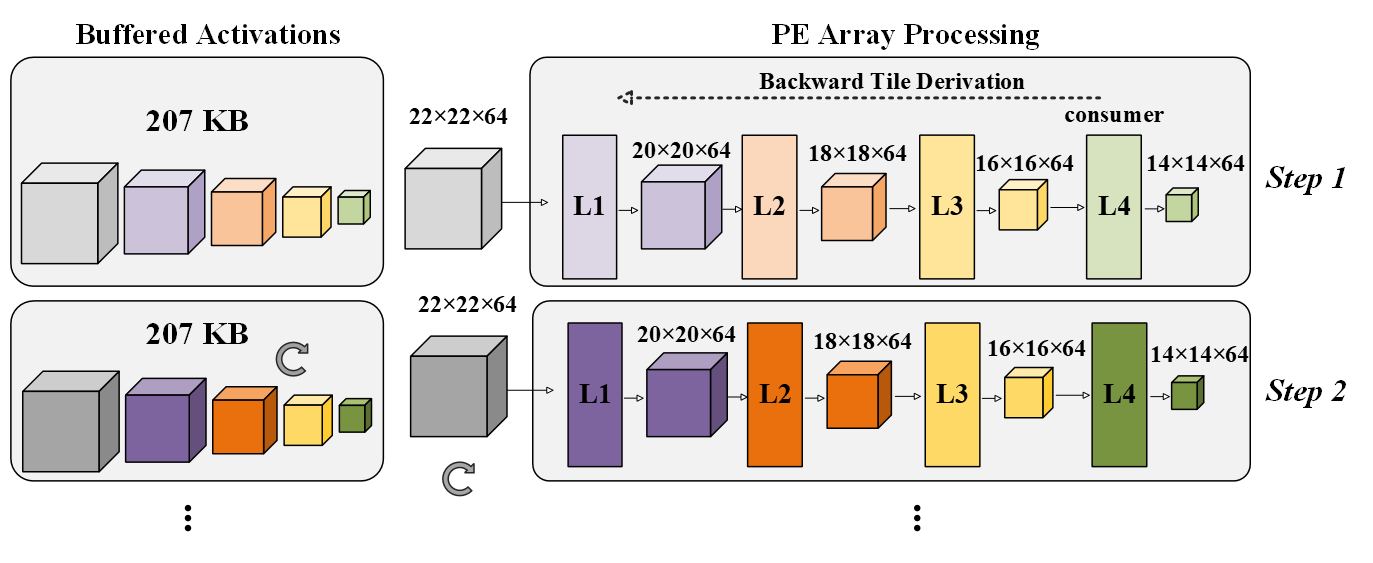}
        \caption{Consumption Centric}
        \label{fig:cons}
    \end{subfigure}
    \caption{Illustration of production-centric and consumption-centric dataflow for a four-layer ResNet18 pipeline segment. (a) Production-centric dataflow derives tiles forward from producers and requires full intermediate feature maps to be buffered, resulting in large global buffer capacity. (b) Consumption-centric dataflow derives tiles backward from consumers, enabling incremental data consumption and reduced on-chip buffering.}
    \Description{Side-by-side illustration of a four-layer ResNet18 pipeline segment. On the left, production-centric dataflow derives tiles forward from producers, so full 56 by 56 by 64 intermediate feature maps must be stored in the global buffer. On the right, consumption-centric dataflow starts from a 14 by 14 by 64 output tile at the last layer and derives tiles backward, growing to 16, 18, 20 and 22 rows and columns toward the segment input, so only small tiles are buffered on-chip.}
    \label{fig:dataflow}
\end{figure}

To highlight the memory savings achieved by consumption-centric dataflow, we revisit the same four-layer ResNet18 pipeline segment discussed in Section~\ref{sec:memory}. As shown in the previous example, production-centric dataflow requires each layer's intermediate activation tensor to reach the full $56 \times 56 \times 64$ size, corresponding to 392 KB in bfloat16 format for the activation alone. Accounting for the input and filter as well, the full simultaneous requirement is even larger, as discussed below. In contrast, consumption-centric dataflow derives tile sizes by starting from the requirements of the final consumer layer rather than from upstream producers. Specifically, we begin with the last layer in the segment (Layer~4) and assume that it processes output tiles of size $14 \times 14 \times 64$, corresponding to 12{,}544 elements. Using this consumer-defined tile size as a constraint, we then work backward through the pipeline and apply Eq.~\ref{eq:tile} to compute the minimum output tile sizes required for each preceding layer in the segment (Fig.~\ref{fig:cons}).
Working backward from this tile with Eq.~\ref{eq:tile}, each layer's $3\times3$ kernel and stride 1 add two rows and columns per step, so the required output tile grows to $16 \times 16 \times 64$ for Layer~3, $18 \times 18 \times 64$ for Layer~2, $20 \times 20 \times 64$ for Layer~1, and $22 \times 22 \times 64$ (30{,}976 elements) for the segment input (Fig.~\ref{fig:cons}).

Within the pipelined segment, one layer's tile is computed at a time, but data is handed directly to the next layer on-chip rather than returned to DRAM between layers. Each layer requires its own input tile, output tile, and filter weights simultaneously to compute its result. ResNet18 Layer~1, which processes the segment input of 30{,}976 elements and produces an output tile of 25{,}600 elements, uses a 36{,}864-element filter and has the largest working-set
requirement at 93{,}440 elements, corresponding to approximately 182.5~KB in bfloat16 format. In contrast, an interior layer such as Layer~2 receives its input directly from the preceding layer and hands its output to the next, both on-chip, so neither can be reduced below its full $56 \times 56 \times 64$ tensor size. Together with its filter, this requires 856~KB of global SRAM, which is \textbf{$\bm{4.7\times}$} the 182.5~KB needed for the consumption-centric dataflow (Fig.~\ref{fig:dataflow}). At each step, the pipeline moves on to the next spatial region of the feature maps, processing them tile by tile without ever buffering a complete intermediate tensor.

By eliminating the need to buffer complete intermediate feature maps, consumption-centric dataflow enables deep inter-layer pipelines to execute within substantially smaller on-chip buffers. As discussed earlier, this reduction in buffer capacity directly lowers memory die area and its associated embodied carbon footprint in 3D DNN accelerators. Specifically, we formulate a consumption-centric mapping procedure that determines feasible pipeline segments and their corresponding tile sizes for a given hardware configuration. This procedure evaluates whether inter-layer pipelining can be supported under global buffer constraints while minimizing the amount of intermediate data that must be buffered during execution. This mapping process ensures that buffer capacity constraints are respected while enabling aggressive inter-layer pipelining. The procedure consists of two main steps: (i) segment generation and (ii) consumption-centric tile optimization.

\textbf{Segment Generation:} Given a DNN model represented as a directed acyclic graph (DAG), we generate candidate pipeline segments by partitioning the network into blocks of consecutive layers. A segment is considered valid if all layers within the block can execute together without violating data dependencies or execution ordering constraints.

\textbf{Output Tile Optimization:} For each valid segment, we apply a three-stage consumption-centric mapping flow adapted from~\cite{tan2024cocco} to determine tile sizes and memory allocation across the entire segment:
\begin{enumerate}[itemsep=1pt, topsep=2pt, parsep=0pt]
    \item \textbf{\textit{Stage 1 - Output Tile Size Selection:}}\label{stage1} We enumerate every divisor of the final consumer layer's output dimension as a candidate output tile size. For each of these candidates, we derive the corresponding backward tile chain for the entire segment (Stage~2), verify that it fits within the available global buffer, and then fully schedule the resulting segment to estimate its performance. The candidate that yields the best segment performance is chosen and this output tile size serves as the starting point for backward tile derivation.
    \item \textbf{\textit{Stage 2 - Backward Tile Derivation:}}\label{stage2} Starting from the output tile size determined in Stage~1, we traverse the segment in reverse topological order to compute the required tile sizes for all preceding layers. For each producer layer, we apply Eq.~\ref{eq:tile} to derive its output tile dimensions based on the input requirements of its consumer. For layers with multiple consumers, such as those found in residual connections, we compute tile requirements for each consumer and use their Least Common Multiple (LCM) to ensure that a single producer update satisfies all downstream layers at each computation step.
    \item \textbf{\textit{Stage 3 - Memory Update Calculation:}}\label{stage3} Since each tile covers only a fraction of the final layer's full output, this process must repeat multiple times to cover the whole segment. Each of these repeats is one memory update, and the total number of memory updates is simply the final layer's full output height divided by its chosen tile height. In our example, Layer 4's output is 56 rows tall, and its chosen tile is 14 rows tall, so the backward tile-derivation process repeats $56 / 14 = 4$ times to complete the segment. For layers with multiple consumers, the number of memory updates is combined across branches using the LCM rule described above.
\end{enumerate}
This three-stage procedure produces a complete mapping specification for each segment, including per-layer tile sizes, memory allocation, and update schedules. Since only one layer computes at a time, the global buffer requirement is simply the largest single layer's input, output, and filter footprint, allowing the design space exploration to directly evaluate the memory feasibility and carbon impact of consumption-centric execution for each candidate architecture.

The computational cost of the mapping procedure is dominated by Stage~1's candidate search. Let $h_{\text{ofm}}$ be the output feature map height of the segment's final consumer layer and $d(h_{\text{ofm}})$ its number of divisors, so Stage~1 considers $d(h_{\text{ofm}})$ candidate tile sizes. For typical spatial dimensions this number is small, e.g., 8 for $h_{\text{ofm}} = 56$. Each candidate is first checked against the global buffer at negligible cost, and only feasible candidates proceed to full segment scheduling, which dominates the cost. All feasible candidates are scheduled and the one with the lowest delay is kept, so the overhead grows with the number of feasible candidates rather than with all $d(h_{\text{ofm}})$ divisors. Since the effectiveness of consumption-centric dataflow depends strongly on hardware parameters such as the PE array dimensions and the available buffer capacity, the mapping must be explored jointly with the architecture, as described next.

\subsection{Hardware and Dataflow design space exploration}\label{sec:ga}

Our framework employs a two-level design space exploration (DSE) strategy to systematically navigate the large design space of carbon-efficient 3D DNN accelerators. At the first level, a genetic algorithm explores candidate hardware configurations defined by PE array dimensions and local/global buffer capacities. At the second level, for each hardware configuration a mapping evaluation identifies feasible inter-layer pipeline segments and their dataflow schedules, minimizing inference delay under buffer and accuracy constraints. Although the two levels are conceptually distinct, they are tightly coupled: hardware parameters determine the feasibility and effectiveness of mapping decisions, while mapping quality determines how efficiently the available hardware is utilized. This hierarchical interaction enables the DSE to jointly reason about architecture, mapping, and carbon efficiency in a unified optimization process.
This separation is intentional: hardware configuration selection involves a large, discrete, and non-convex search space motivating the evolutionary approach detailed in Section~\ref{ga_section}, whereas dataflow mapping and scheduling for a fixed hardware configuration exhibit structured optimal subproblems that can be solved exactly.

\subsubsection{Level 1: Genetic algorithm for Hardware Exploration}\label{ga_section}

The first level of the proposed design space exploration employs a genetic algorithm to explore the hardware configuration space and identify accelerator designs that minimize the \textit{Carbon Delay Product (CDP)}. This formulation enables the systematic selection of hardware configurations that balance inference performance and embodied carbon footprint, a trade-off that is particularly difficult in 3D memory-on-logic architectures  due to increased fabrication complexity and energy costs. 

\textbf{Chromosome Encoding.} Each candidate accelerator design is represented as a \textit{chromosome} that encodes the key architectural parameters influencing performance, memory capacity, and carbon footprint. Specifically, each chromosome is defined as:
\begin{equation}
    \mathbf{C} = \{ P_{\text{width}}, P_{\text{height}}, B_{\text{local}}, B_{\text{global}} \}
    \label{eq:chromosome}
\end{equation}
where:
\begin{inparaenum}[(i)]
    \item $P_{\text{width}}, P_{\text{height}}$ denote the PE array dimensions;
    \item $B_{\text{local}}$ represents the local buffer size per PE; and
    \item $B_{\text{global}}$ represents the global SRAM capacity.
\end{inparaenum}
These parameters collectively determine the computational throughput, data reuse potential, and memory footprint of the accelerator.

The resulting hardware design space is vast. With PE array dimensions ranging over $N_P$ discrete values along each axis, and local and global buffer capacities ranging over $N_{local}$ and $N_{global}$ discrete levels respectively, the total number of candidate configurations is $O(N_P^2 \cdot N_{local} \cdot N_{global})$. For the parameter ranges used in this work (Section~\ref{dse_ranges}), this corresponds to $121^2 \times 61 \times 8{,}168 \approx 7.3 \times 10^9$ configurations, which is infeasible to evaluate exhaustively, since each candidate requires a full mapping and scheduling evaluation to determine its delay and embodied carbon.
A genetic algorithm is well-suited to this setting. All four parameters are discrete, and the resulting CDP objective is highly non-convex, since small changes in PE dimensions or buffer capacity can abruptly change which pipeline segments and mappings are feasible rather than producing a smooth change in cost. This combination of a large, discrete, non-convex space motivates evolutionary search, consistent with prior DNN accelerator hardware-mapping exploration methods~\cite{kao2022digamma,kao2020gamma}, and favors efficient exploration over a guarantee of universal optimality.

\textbf{Multiplier Selection.} For each target DNN workload, the exploration enforces a user-defined maximum allowable accuracy degradation (e.g., 1\% or 3\%) to ensure acceptable inference quality. Given a DNN model and an accuracy constraint $\delta$, the framework selects a single approximate multiplier design $M_{\text{approx}}$ from the library described in Section~\ref{sec:approx_mac} that satisfies:
\begin{equation}
    \Delta Acc(M_{\text{approx}}) \leq \delta
    \label{eq:accuracy_constraint}
\end{equation}
where $\Delta Acc(M_{\text{approx}})$ denotes the accuracy loss introduced by replacing exact multiplication with $M_{\text{approx}}$. Among all qualifying designs, the multiplier with the smallest silicon area is selected and deployed uniformly across all PEs. This selection strategy maximizes logic die area reduction—and thus embodied carbon savings—while ensuring that accuracy constraints are preserved.

\textbf{Evolutionary Process.}
The genetic algorithm follows a structured evolutionary process to efficiently explore the hardware design space. Prior to optimization, approximate multipliers are pre-characterized using ApproxTrain simulations~\cite{gong2023approxtrain} to evaluate their impact on inference accuracy. Only multiplier designs that satisfy the predefined accuracy constraint in Eq.~\ref{eq:accuracy_constraint} are retained, ensuring that all explored configurations preserve acceptable inference quality.
\begin{itemize}[itemsep=1pt, topsep=2pt, parsep=0pt]
    \item \textit{Step 1: Initialization.} The algorithm begins by randomly generating an initial population of $N$ candidate hardware configurations, each represented as a chromosome encoding the architectural parameters described earlier.
    \item \textit{Step 2: Fitness Evaluation.} For each chromosome, the fitness function combines embodied carbon $C_{\text{embodied}}$, computed via the carbon model in Section~\ref{sec:embodied_carbon}, and inference delay, obtained from the mapping and scheduling evaluation. This yields the Carbon Delay Product (CDP), that captures the trade-off between performance and manufacturing-related environmental cost.
    \item \textit{Step 3: Selection.} Candidate solutions with lower CDP values are preferentially selected to form the parent pool for the next generation, promoting designs that jointly optimize delay and embodied carbon.
    \item \textit{Step 4: Crossover.} New candidate configurations are generated by recombining architectural parameters from selected parent chromosomes, allowing the exploration of new regions of the design space.
    \item \textit{Step 5: Mutation.} To maintain diversity and avoid premature convergence, random perturbations are applied to selected chromosome parameters, enabling the exploration of additional hardware configurations.
    \item \textit{Step 6: Termination.} The evolutionary process is repeated for a fixed number of generations $G$, at which point the best-performing configurations are identified.
\end{itemize}

For each chromosome $\mathbf{C}$ evaluated at Level~1, the corresponding hardware configuration is passed to Level~2 of the design space exploration. At this stage, the framework determines feasible inter-layer pipeline segments and applies consumption-centric dataflow optimization, as described in Section ~\ref{sec:consumptionc}, to compute the minimum achievable inference delay under the given buffer constraints. This delay is then returned to Level~1, where it is combined with the embodied carbon estimation to compute the CDP and complete the fitness evaluation.

\subsubsection{Level 2: Consumption-Centric Mapping and Dynamic Programming Scheduling}\label{sec:dp}

Given a candidate hardware configuration produced by Level~1, Level~2 evaluates its performance by optimizing the dataflow mapping and execution schedule for the target DNN. This level is responsible for determining how layers are grouped into pipeline segments, how tiles are derived using consumption-centric dataflow, and how segments are scheduled to minimize overall inference delay while respecting buffer constraints.

\textbf{Segment Generation and Feasibility Analysis.}
For a given DNN model, we first generate candidate pipeline segments consisting of consecutive layers. For each candidate segment, we apply the consumption-centric dataflow procedure described in Section~\ref{sec:consumptionc}. Specifically, we execute the three-stage flow—output tile size selection, backward tile derivation, and memory update calculation—to determine the tile sizes, buffer requirements, and execution delay of the segment.
A segment $s$ is considered feasible for the current hardware configuration only if its total buffer requirement $\mathcal{B}(s)$ does not exceed the available global SRAM capacity $B_{\text{global}}$. All feasible segments are collected into the set $\mathcal{S}_{\text{valid}}$, which defines the search space for scheduling.

\textbf{Segment Characterization.}
Let a DNN model consist of layers $\{l_0, l_1, \ldots, l_{N-1}\}$ in topological order. Each valid segment $s \in \mathcal{S}_{\text{valid}}$ is characterized by: (i) $\text{layers}(s) = [l_j, \ldots, l_k]$, its ordered layers; (ii) $\text{start}(s)=j$ and $\text{end}(s)=k$, its first and last layer indices; and (iii) $\text{delay}(s)$, its execution delay, computed using the performance model in~\cite{gao2019tangram}.

\textbf{Dynamic Programming Scheduling.}
Given the set of feasible segments $\mathcal{S}_{\text{valid}}$, the scheduling problem is to select a non-overlapping sequence of segments that covers all layers from $l_0$ to $l_{N-1}$ while minimizing total inference delay. We solve this problem using dynamic programming.
Because the segment scheduling problem exhibits optimal substructure, where the optimal execution of the first $i$ layers depends only on the optimal execution of preceding layers, we employ dynamic programming to guarantee globally optimal scheduling under buffer constraints. Let $\mathcal{D}[i]$ denote the minimum delay required to execute all layers from $l_0$ through $l_i$. The recurrence relation is defined as:
\begin{equation}
\mathcal{D}[i] = \min_{\substack{s \in \mathcal{S}_{\text{valid}} \\ \text{end}(s) = i}} 
\left\{ \mathcal{D}[\text{start}(s) - 1] + \text{delay}(s) \right\}
\label{eq:dp}
\end{equation}
with the base case $\mathcal{D}[-1] = 0$.
For each layer $l_i$, the algorithm evaluates all valid segments that end at $l_i$ and selects the one that yields the minimum cumulative delay when combined with the optimal schedule for preceding layers. The final optimal execution schedule for the DNN corresponds to the state sequence $\{\mathcal{D}[0], \mathcal{D}[1], \ldots, \mathcal{D}[N-1]\}$.

\begin{algorithm}[t]
    \caption{Carbon-Aware Hardware-Mapping Co-Exploration}
    \label{alg:overall}
    \begin{algorithmic}[1]
      \Require DNN model $M$, technology node $T$, accuracy constraint $\delta$, population size $N$, number of generations $G$
      \Ensure Best design found $(C^*, M_{\mathrm{approx}}, \operatorname{schedule}(C^*), \operatorname{delay}(C^*), \operatorname{carbon}(C^*))$
      \State Characterize multiplier library $\mathcal{U}_T$ for technology node $T$
      \State $\mathcal{U}_T^\delta \gets
      \{u \in \mathcal{U}_T \mid \Delta\mathit{Acc}(u) \leq \delta\}$
      \Comment{Eq.~\ref{eq:accuracy_constraint}}
      \State $M_{\mathrm{approx}} \gets
      \arg\min_{u \in \mathcal{U}_T^\delta} \operatorname{Area}(u)$
      \State Initialize population
      $P^{(0)} \gets \{C_1, \ldots, C_N\}$,
      where
      $C_i = \{P_{\mathrm{width}}, P_{\mathrm{height}},
      B_{\mathrm{local}}, B_{\mathrm{global}}\}_i$
      \Comment{Eq.~\ref{eq:chromosome}}
      \State $C^* \gets \varnothing$, \quad $\operatorname{CDP}(C^*) \gets \infty$
      \For{$g = 1$ to $G$}
        \For{each $C \in P^{(g-1)}$}
          \State Generate candidate pipeline segments for $M$
          \Comment{Section~\ref{sec:dp}}
          \For{each candidate segment $s$}
            \State Select the best feasible output tile and its tile chain via Eq.~\ref{eq:tile}
            \Comment{Stages \ref{stage1}--\ref{stage2}}
            \If{a feasible tile exists}
              \State Schedule $s$; record its tile sizes, memory-update count, and delay 
              \Comment{Stage \ref{stage3}}
            \EndIf
          \EndFor
          \State $S_{\mathrm{valid}}(C) \gets$ successfully scheduled segments
          \State $\operatorname{schedule}(C) \gets$ DP-optimal segment sequence over $S_{\mathrm{valid}}(C)$
          \Comment{Eq.~\ref{eq:dp}}
          \State $\operatorname{delay}(C) \gets$ total delay of $\operatorname{schedule}(C)$
          \State $\operatorname{carbon}(C) \gets
          C_{\mathrm{embodied}}(C,M_{\mathrm{approx}})$
          \Comment{Eq.~\ref{eq:emb}}
          \State $\operatorname{CDP}(C) \gets
          \operatorname{delay}(C) \times \operatorname{carbon}(C)$
          \If{$\operatorname{CDP}(C) < \operatorname{CDP}(C^*)$}
            \State $C^* \gets C$
          \EndIf
        \EndFor
        \State $P^{(g)} \gets$
        Selection, Crossover, and Mutation applied to $P^{(g-1)}$
        ranked by CDP
      \EndFor
      \State \Return
      $(C^*, M_{\mathrm{approx}}, \operatorname{schedule}(C^*), \operatorname{delay}(C^*), \operatorname{carbon}(C^*))$
    \end{algorithmic}
  \end{algorithm}

\textbf{Impact of Consumption-Centric Dataflow.}
By generating segments with consumption-centric dataflow, the framework produces a significantly larger and more diverse set of feasible segments $\mathcal{S}_{\text{valid}}$ compared to production-centric approaches~\cite{gao2019tangram}. 
In this hierarchical process, Level~1 proposes hardware configurations, while Level~2 deterministically evaluates their performance by identifying the minimum achievable inference delay under consumption-centric execution, ensuring that hardware exploration is guided by accurate, mapping-optimal performance feedback. Algorithm~\ref{alg:overall} brings the two levels together into a single procedure, making explicit how multiplier selection, hardware exploration, consumption-centric mapping and scheduling (Section~\ref{sec:dp}) interact across one full optimization process.

%% file: evaluation.tex
\section{Experimental Evaluation}

\subsection{Experimental Setup}

We evaluate our framework across three technology nodes (45nm, 14nm, 7nm) to demonstrate scalability across mature and advanced fabrication processes. The clock frequencies for each node are set to 500 MHz (45nm), 940 MHz (14nm), and 1050 MHz (7nm), representing typical operation modes for edge DNN accelerators.

\subsubsection{DNN Workloads and Datasets}
Our evaluation spans two application domains using widely adopted benchmark datasets. For image classification, we use ImageNet~\cite{deng2009imagenet} and evaluate a diverse set of convolutional neural networks, including VGG16, VGG19, ResNet18, ResNet50, DenseNet121, InceptionV3, and the transformers DeiT-Tiny and Swin-T, spanning a broad range of architectural characteristics, from deep sequential convolutional structures (VGG16, VGG19) to residual connections (ResNet18, ResNet50), densely connected layers (DenseNet121), and attention-based architectures (DeiT-Tiny, Swin-T). We additionally evaluate audio classification using the ESC-50 dataset~\cite{piczak2015esc}. Following standard transfer learning practices for audio analysis~\cite{heggan2024pixels}, image-trained CNN architectures are applied to mel-spectrogram representations of audio signals, alongside audio-specific transformer architectures, which are natively designed for spectrogram input. In this setting, we evaluate VGG16, VGG19, ResNet18, ResNet50, DenseNet121, EfficientNetB0, and the audio transformers AST and HTS-AT, enabling a consistent comparison across both image and audio workloads.

\subsubsection{Approximate Multipliers}
We construct the approximate multiplier library across all three technology nodes considered in this study. For the 45nm node, we use the post-synthesis area data of the EvoApprox library~\cite{mrazek2017evoapprox8b}, both for its multipliers and for the adders inside our MBM and Mitchell variants. For the 14nm and 7nm nodes, we synthesize the approximate multiplier designs using the Synopsys Design Compiler to obtain accurate area estimates under advanced technology scaling.
To evaluate the impact of approximation on inference accuracy, we integrate the synthesized multiplier netlists into ApproxTrain~\cite{gong2023approxtrain}. Each candidate design is evaluated under accuracy degradation thresholds of 1\% and 3\%, and only those multipliers that satisfy the specified accuracy constraints for a given DNN model are retained for further exploration.

\subsubsection{Design Space Exploration}\label{dse_ranges}
The design space exploration is performed using a genetic algorithm with a population size of 24 chromosomes evolved over 100 generations. Each chromosome encodes four architectural parameters, including the PE array width and height (from 8 to 128 in steps of 1), the local buffer size (from 64 to 1024 bytes in steps of 16 bytes), and the global SRAM capacity (from 25\,KB to 8\,MB in steps of 1\,KB). For each candidate hardware configuration, we apply consumption-centric dataflow mapping~\cite{tan2024cocco} using an extended version of the nn-dataflow tool~\cite{gao2019tangram}. The fitness function of the genetic algorithm is defined as the minimization of the Carbon Delay Product (CDP), jointly capturing performance and embodied carbon trade-offs.

\subsubsection{Carbon Modeling}
Embodied carbon estimation is performed using realistic 3D integration parameters derived from a fabricated AR/VR System-on-Chip~\cite{wu202411}, including hybrid bonding for inter-die connections, Through-Silicon-Via (TSV) packaging, and face-to-face wafer stacking. The Carbon Footprint Per Area (CFPA), area scaling trends, and yield values across different technology nodes are obtained from the methodologies presented in~\cite{zhao20243d, sudarshan2024eco}. This combination enables consistent and technology-aware estimation of embodied carbon across all evaluated fabrication processes.

\subsubsection{Baselines}
We compare our framework against five baseline configurations, which together with our approach vary arithmetic accuracy (exact or approximate), execution paradigm (layer-by-layer or inter-layer), and dataflow (production- or consumption-centric), isolating each factor's individual contribution:
\begin{inparaenum}
    \item \texttt{3D-CDP}~\cite{byun2024energy}: exact and layer-by-layer, representing the state-of-the-art in 3D carbon-aware design without approximation or pipelining;
    \item \texttt{3D-Inter-layer}, based on~\cite{gao2019tangram}: exact, inter-layer, production-centric;
    \item \texttt{3D-Inter-layer-Cons}~\cite{tan2024cocco}: exact, inter-layer, consumption-centric, isolating the effect of consumption-centric dataflow against \texttt{3D-Inter-layer};
    \item \texttt{3D-Appx-CDP}~\cite{11130323}: approximate and layer-by-layer;
    \item \texttt{3D-Appx-Inter-layer}: approximate, inter-layer, production-centric;
    \item \texttt{Ours}: approximate, inter-layer, consumption-centric, jointly optimizing logic and memory.
\end{inparaenum}
For approximation-based methods, we consider 1\% and 3\% accuracy-drop thresholds. All configurations use the same hardware search space, GA population size, and generation count, so that differences in optimal solutions arise solely from arithmetic approximation, execution paradigm, and dataflow strategy.

\subsection{Performance and Embodied Carbon Results}

\subsubsection{Image Classification - ImageNet}
\begin{figure}[t]
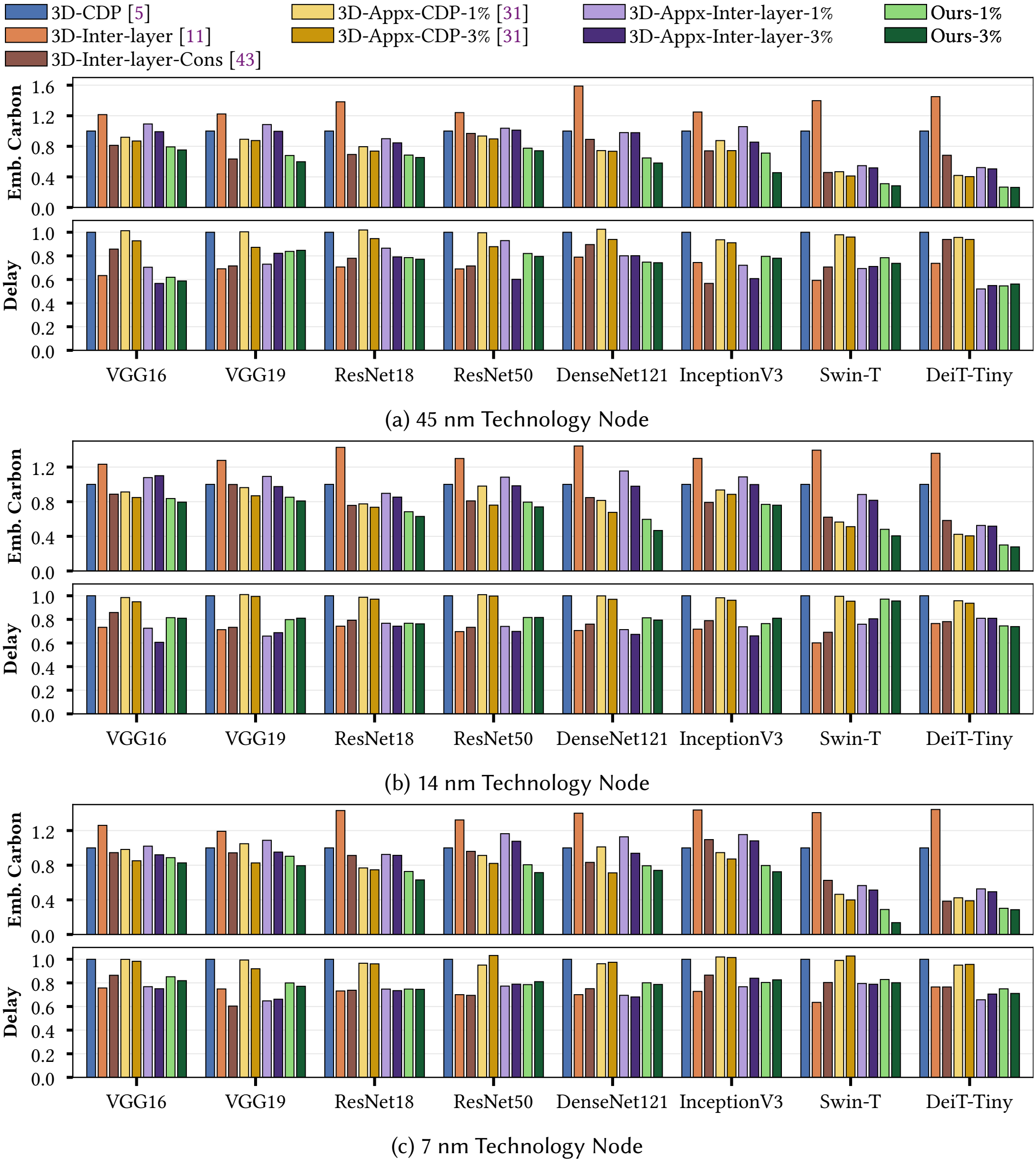

    \centering
    \begin{subfigure}{\linewidth}
        \centering
        \footnotesize
        \resizebox{\linewidth}{!}{\input{plots/ImageNet/imagenet_legend.pgf}}
    \end{subfigure}
    \begin{subfigure}{\linewidth}
        \centering
        \footnotesize
        \resizebox{\linewidth}{!}{\input{plots/ImageNet/imagenet_45nm.pgf}}
        \caption{45 nm Technology Node}
        \label{fig:imagenet_45nm}
    \end{subfigure}
    \begin{subfigure}{\linewidth}
        \centering
        \footnotesize
        \resizebox{\linewidth}{!}{\input{plots/ImageNet/imagenet_14nm.pgf}}
        \caption{14 nm Technology Node}
        \label{fig:imagenet_14nm}
    \end{subfigure}
    \begin{subfigure}{\linewidth}
        \centering
        \footnotesize
        \resizebox{\linewidth}{!}{\input{plots/ImageNet/imagenet_7nm.pgf}}
        \caption{7 nm Technology Node}
        \label{fig:imagenet_7nm}
    \end{subfigure}
    \caption{Normalized embodied carbon footprint and inference delay for image classification -- ImageNet}
    \Description{Three pairs of grouped bar charts, one pair per technology node (45 nm, 14 nm and 7 nm). In each pair, the upper chart shows normalized embodied carbon and the lower chart shows normalized inference delay for eight ImageNet models (VGG16, VGG19, ResNet18, ResNet50, DenseNet121, InceptionV3, Swin-T and DeiT-Tiny) under nine configurations, from the exact layer-by-layer baseline to the proposed method at 1 and 3 percent accuracy loss. The proposed method generally shows the lowest embodied carbon, with the largest reductions for the transformer models, while the exact inter-layer production-centric baseline shows the highest carbon.}
    \label{fig:imagenet}
\end{figure}

Figure~\ref{fig:imagenet} presents the normalized inference delay and embodied carbon footprint across technology nodes for ImageNet classification. Our approach consistently outperforms layer-by-layer baselines (\texttt{3D-CDP} and \texttt{3D-Appx-CDP}) while remaining competitive with inter-layer pipelined designs (\texttt{3D-Inter-layer}). Across evaluated models and technology nodes, \texttt{Ours} delivers delay reductions of up to 45\% compared to the exact \texttt{3D-CDP} baseline. Compared to \texttt{3D-Appx-CDP}, which uses layer-by-layer execution, our inter-layer  pipelined approach provides significant speedup by optimizing end-to-end model execution rather than individual layer performance.

On the carbon side, our framework achieves substantial reductions across all technology nodes and accuracy thresholds, ranging from approximately 10\% to over 85\% depending on the network and technology node. Convolutional networks (VGG16, VGG19, ResNet18, ResNet50, DenseNet121, InceptionV3) see reductions concentrated in the 10--40\% range, reaching as high as 53--55\% for DenseNet121 and InceptionV3 at the 3\% accuracy threshold. The attention-based architectures (Swin-T, DeiT-Tiny) see substantially larger reductions, frequently exceeding 65\% and reaching 86\% for Swin-T at 7nm, reflecting both their tolerance to aggressive approximation and their large production-centric buffer requirements, which leave more memory-die area available for reduction under consumption-centric mapping. \texttt{3D-Inter-layer} yields the highest carbon levels among the baselines, confirming that production-centric buffering, which must store complete intermediate feature maps for pipelined layers, drives the exploration toward larger memory dies and increases carbon footprint relative to layer-by-layer execution.

Comparing our framework with our previous approximation-based method~\cite{11130323}, our current approach achieves additional carbon savings of up to 40\% at 45nm, and up to 31\% at 14nm, through the combination of area-efficient MBM/Mitchell's multiplier variants and the consumption-centric dataflow. Notably, these gains persist at 7nm, where approximation-only techniques lose effectiveness due to increased interconnect overhead: our framework still achieves an average carbon reduction of approximately 18\% over \texttt{3D-Appx-CDP} at this node, reaching as high as 66\% for Swin-T. Furthermore, relaxing the accuracy drop threshold from 1\% to 3\% provides an additional carbon reduction averaging roughly 10-13\% but reaching as high as 53\% for Swin-T at 7nm, generally with a modest delay difference.

\subsubsection{Audio Classification - ESC-50}
\begin{figure}[t]
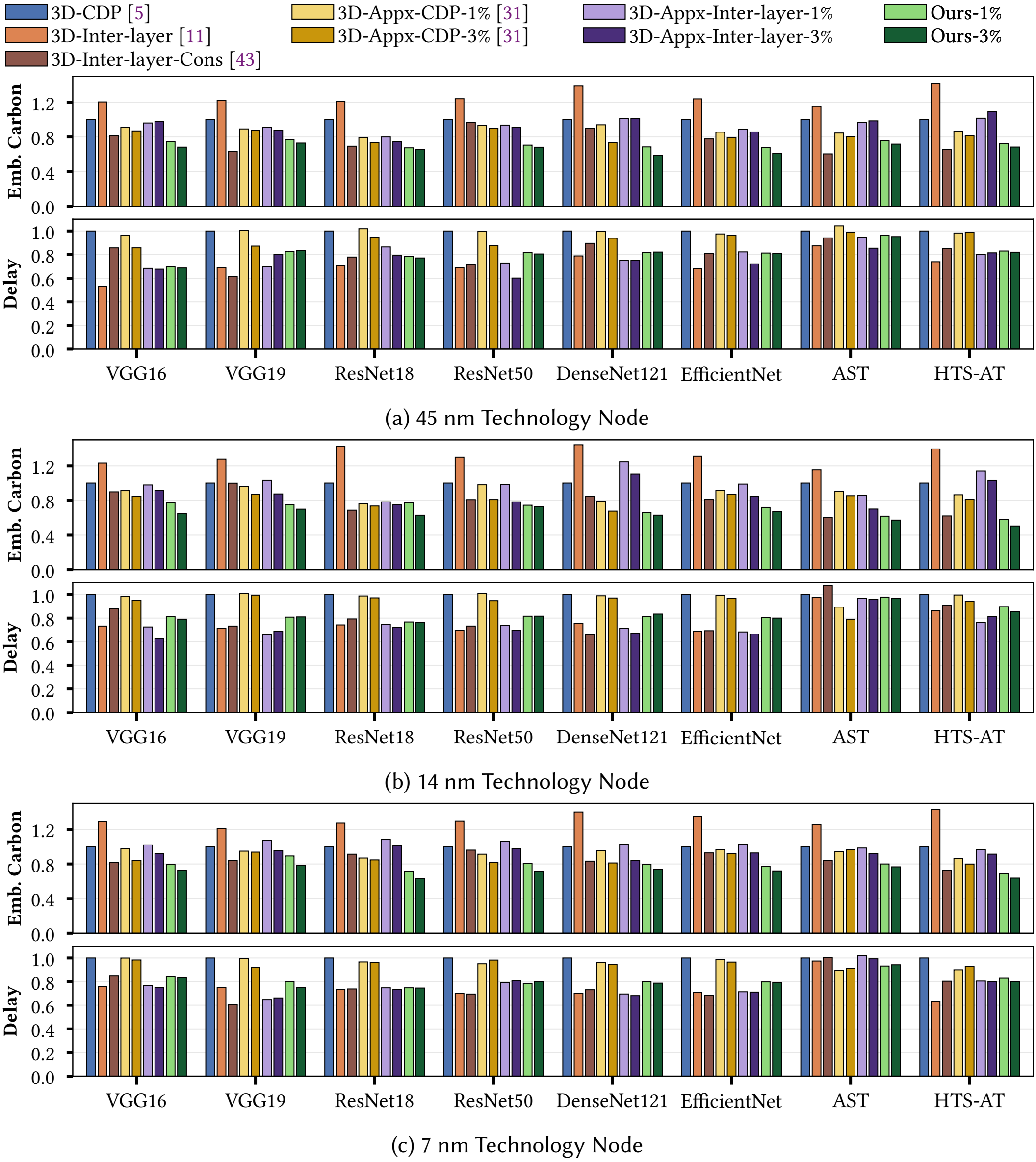

\centering
\begin{subfigure}{\linewidth}
    \centering
    \footnotesize
    \resizebox{\linewidth}{!}{\input{plots/ESC_50/esc50_legend.pgf}}
\end{subfigure} 
\begin{subfigure}{\linewidth}
    \centering
    \footnotesize 
    \resizebox{\linewidth}{!}{\input{plots/ESC_50/esc50_45nm.pgf}}
    \caption{45 nm Technology Node}
    \label{fig:esc50_45nm}
\end{subfigure}
\hfill
\begin{subfigure}{\linewidth}
    \centering
    \footnotesize 
    \resizebox{\linewidth}{!}{\input{plots/ESC_50/esc50_14nm.pgf}}
    \caption{14 nm Technology Node}
    \label{fig:esc50_14nm}
\end{subfigure}
\hfill
\begin{subfigure}{\linewidth}
    \centering
    \footnotesize 
    \resizebox{\linewidth}{!}{\input{plots/ESC_50/esc50_7nm.pgf}}
    \caption{7 nm Technology Node}
    \label{fig:esc50_7nm}
\end{subfigure}
\caption{Normalized embodied carbon footprint and inference delay for audio classification - ESC-50}
\Description{Three pairs of grouped bar charts, one pair per technology node (45 nm, 14 nm and 7 nm). In each pair, the upper chart shows normalized embodied carbon and the lower chart shows normalized inference delay for eight audio models (VGG16, VGG19, ResNet18, ResNet50, DenseNet121, EfficientNet, AST and HTS-AT) under the same nine configurations as the ImageNet figure. The proposed method reduces embodied carbon across models, with a narrower range of savings than on ImageNet, and AST shows the smallest delay reduction.}
\label{fig:esc50}
\end{figure}

Figure~\ref{fig:esc50} presents the normalized inference delay and embodied carbon footprint across technology nodes for ESC-50 audio classification tasks. \texttt{Ours} delivers delay reductions up to approximately 30\% compared to the exact \texttt{3D-CDP} baseline. AST consistently shows the smallest delay reductions among all evaluated networks, since it employs a global attention over a long token sequence and therefore requires a large key/value set to be present on the global buffer regardless of dataflow strategy, limiting the benefit from both inter-layer pipelining and consumption-centric tiling. Compared to \texttt{3D-Appx-CDP}, which uses layer-by-layer execution, our inter-layer pipelined approach provides significant speedup by optimizing end-to-end model execution rather than individual layer performance for the remaining networks.

Embodied carbon reductions, on the other hand, range from approximately 11\% to 50\% across all technology nodes and accuracy thresholds, notably narrower than the range observed on ImageNet. This narrower range reflects the lower approximation resilience of the audio-adapted DNN models evaluated on ESC-50, which allows fewer area-efficient multiplier designs to satisfy the 1\%-3\% accuracy constraint. As on ImageNet, \texttt{3D-Inter-layer} again yields the highest carbon levels among the baselines, confirming that production-centric buffering undermines the carbon benefits of inter-layer pipelining regardless of workload domain.

\subsection{Accuracy and CDP Tradeoff}
\begin{figure}[h!]
    \centering
    \footnotesize
    \resizebox{\linewidth}{!}{\input{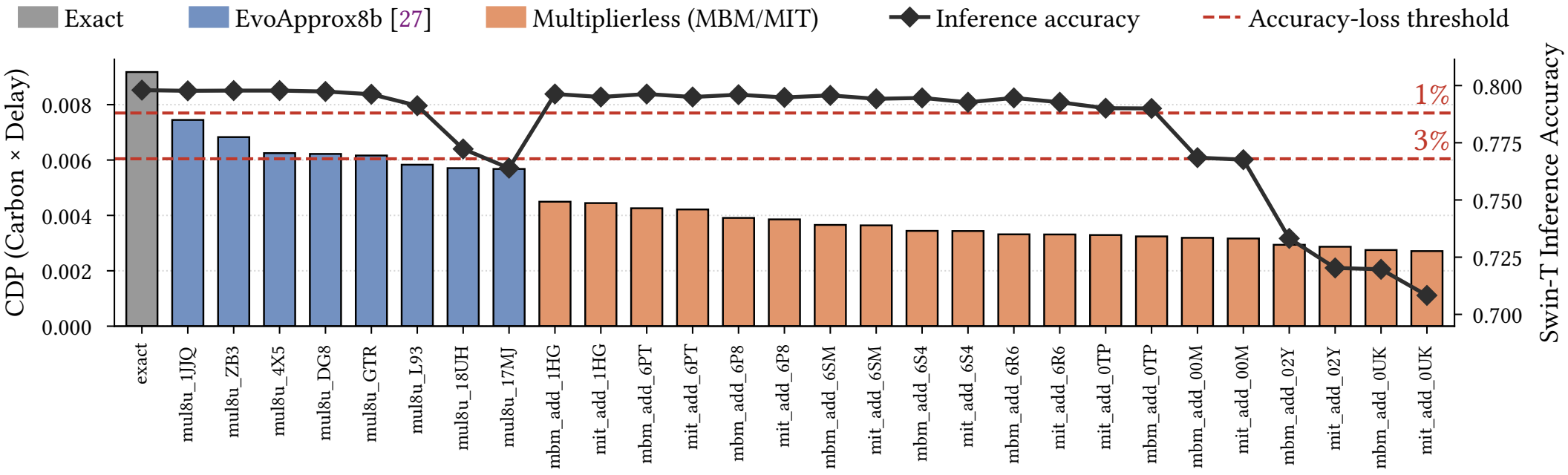}}
    \caption{Swin-T (ImageNet, 45\,nm) CDP by multiplier circuit, ordered by decreasing MAC area (exact, EvoApprox8b~\cite{mrazek2017evoapprox8b}, multiplierless).}
    \Description{Bar chart of carbon-delay product for Swin-T on ImageNet at 45 nm, with one bar per multiplier circuit ordered by decreasing MAC area: the exact multiplier, eight EvoApprox8b designs, and then the multiplierless MBM and Mitchell variants. The carbon-delay product decreases steadily from left to right. A line on a secondary axis shows inference accuracy decreasing along the same order, with horizontal markers at the 1 and 3 percent accuracy-loss thresholds.}
    \label{fig:swin_t_sweep}
\end{figure}
Figure~\ref{fig:swin_t_sweep} presents the best CDP found for Swin-T (ImageNet, 45nm) with every multiplier circuit in our approximation library, ordered by decreasing MAC area. CDP declines consistently across this ordering, from the exact multiplier through the eight EvoApprox8b designs to the multiplierless MBM and Mitchell's variants. The trend spans two distinct circuit families. EvoApprox8b designs simplify the logic but retain a true multiplier array, so they occupy the upper portion of the area range. The multiplierless MBM and Mitchell's designs instead replace multiplication with addition in the logarithmic domain, eliminating the resource-intensive multiplier array and reaching substantially smaller area and CDP. The secondary axis tracks Swin-T's inference accuracy along the same ordering, with the 1\% and 3\% accuracy-loss thresholds marked explicitly. Accuracy drops below the 3\% threshold for the smallest EvoApprox8b design, whereas most multiplierless variants remain within 1\% of the exact accuracy despite their much smaller area. The multiplierless designs therefore achieve both lower CDP and higher accuracy than the most aggressive EvoApprox8b designs, and only the smallest of them exceed the accuracy budgets used in our evaluation.

\subsection{Design-Space Exploration and Convergence}
\begin{figure}[!h]
      \centering
      \footnotesize
      \begin{subfigure}[b]{0.245\textwidth}
          \centering
          \includegraphics[width=\textwidth]{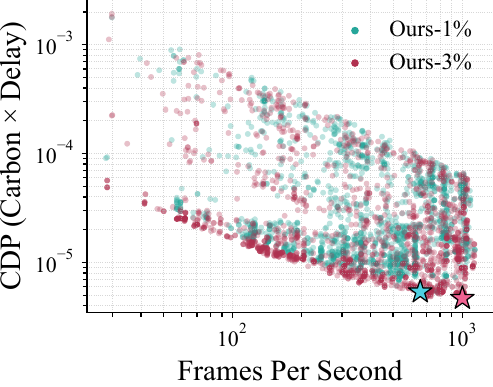}
          \caption{}
          \label{fig:resnet50_cdp_fps}
      \end{subfigure}\hfill
      \begin{subfigure}[b]{0.245\textwidth}
          \centering
          \includegraphics[width=\textwidth]{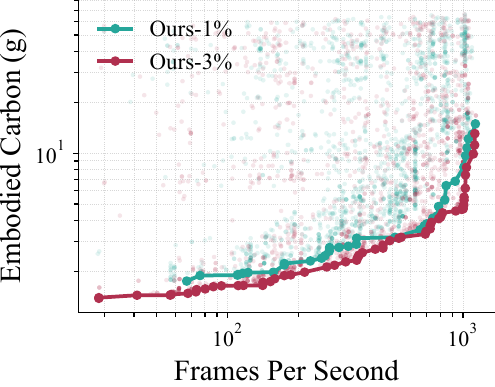}
          \caption{}
          \label{fig:resnet50_carbon_fps}
      \end{subfigure}\hfill
      \begin{subfigure}[b]{0.49\textwidth}
          \centering
          \includegraphics[width=\textwidth]{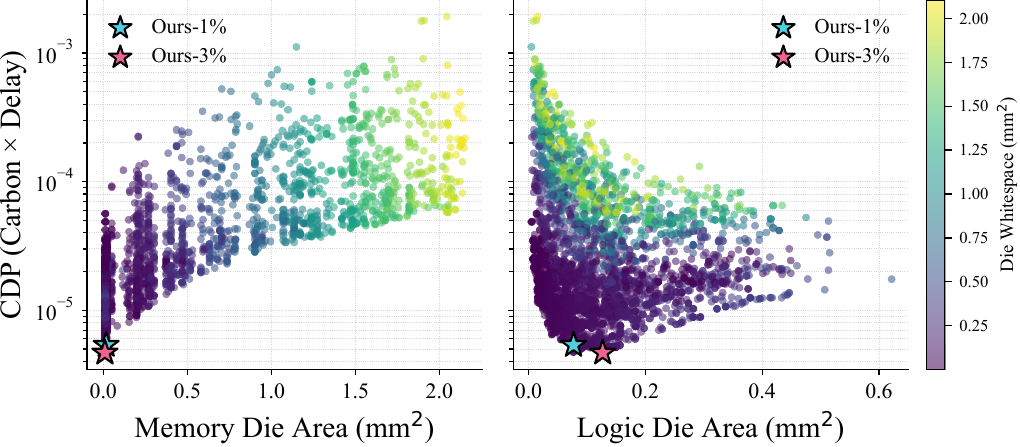}
          \caption{}
          \label{fig:resnet50_area_cdp}
      \end{subfigure}\hfill
      \begin{subfigure}[b]{0.51\textwidth}
          \centering
          \resizebox{\textwidth}{!}{\input{plots/convergence/resnet50_convergence.pgf}}
          \caption{}
          \label{fig:resnet50_convergence}
      \end{subfigure}\hfill
      \begin{subfigure}[b]{0.48\textwidth}
          \centering
          \resizebox{\textwidth}{!}{\input{plots/convergence/gbuf_convergence.pgf}}
          \caption{}
          \label{fig:resnet50_gbuf_convergence}
      \end{subfigure}
      \caption{ResNet50 (7nm) design-space and convergence behavior under consumption centric, approximate DSE: (a) CDP vs. FPS, (b) Embodied carbon footprint vs. FPS, (c) Memory- and Logic-die area vs. CDP, colored by die whitespace, (d) Best-so-far CDP convergence across all inter-layer pipelined baselines, (e) Global-buffer-size convergence, production- vs. consumption-centric dataflow.}
      \Description{Five panels for ResNet50 at 7 nm under the proposed method at 1 and 3 percent accuracy loss. Panel (a) is a scatter plot of carbon-delay product against frames per second, with the minimum design starred. Panel (b) plots embodied carbon against frames per second with the Pareto frontier traced. Panel (c) plots carbon-delay product against memory-die area and logic-die area, with points colored by die whitespace; the best designs have the smallest memory dies but a moderate logic-die area. Panel (d) shows best-so-far carbon-delay product over 100 generations for the inter-layer baselines, where the proposed method converges lowest. Panel (e) shows global buffer size over generations, where production-centric dataflow settles near 500 KB while consumption-centric dataflow keeps shrinking to about 240 KB.}
      \label{fig:resnet50_ours_block}
\end{figure}

Figure~\ref{fig:resnet50_ours_block} presents ResNet50 (7nm) design-space and convergence behavior. Figures~\ref{fig:resnet50_cdp_fps} and \ref{fig:resnet50_carbon_fps} show CDP and embodied carbon against inference throughput (FPS) across both approximate consumption-centric dataflow executions (Ours 1\% and 3\% accuracy thresholds), with the minimum-CDP design starred in Figure~\ref{fig:resnet50_cdp_fps} and the Pareto-optimal frontier traced in Figure~\ref{fig:resnet50_carbon_fps}. Results in Figure~\ref{fig:resnet50_carbon_fps} directly identify the ``perfect spot'' in the performance-carbon tradeoff: configurations beyond the frontier's knee gain little additional throughput for a disproportionate increase in embodied carbon, while configurations at lower throughput sacrifice throughput without a corresponding carbon benefit.

Figure~\ref{fig:resnet50_area_cdp} relates the same explored configurations to their memory-die and logic-die area respectively, with each point colored by its resulting die whitespace ($mm^2$), again with the minimum-CDP design starred for each accuracy threshold. On the memory die, CDP rises together with area and whitespace, so minimizing memory-die area correlates closely with lower CDP, while the minimum-CDP design sits at the smallest memory-die areas explored. On the logic die, however, area alone does not predict the accelerator's CDP, since even among the smallest logic-die areas explored the CDP spans almost two orders of magnitude. The minimum-CDP design therefore does not sit at the smallest logic-die area explored, but at a moderate logic-die area where whitespace remains low without sacrificing the delay achieved through a larger and more capable PE array. 

Figures~\ref{fig:resnet50_convergence} and \ref{fig:resnet50_gbuf_convergence} characterize the optimization process itself. Figure~\ref{fig:resnet50_convergence} tracks the best-so-far CDP across generations for the inter-layer baselines evaluated for ResNet50 at 7nm, exact and approximate, production-centric and consumption-centric alike. Across all scenarios shown, \texttt{Ours-1\%} and \texttt{Ours-3\%} converge to the lowest CDP, confirming that jointly applying approximation and consumption-centric dataflow outperforms either optimization applied in isolation, and that the search continues to refine these two configurations well beyond the early generations rather than converging prematurely.  Figure~\ref{fig:resnet50_gbuf_convergence} compares the global buffer capacity selected under production-centric inter-layer pipelining (\texttt{3D-Appx-Inter-layer}) against our consumption-centric dataflow (\texttt{Ours}) across the same generation range. Production-centric dataflow plateaus at approximately 500 KB, constrained by the requirement to buffer complete  intermediate tensors for pipelined layers. Consumption-centric dataflow continues to reduce buffer capacity throughout the search, converging to approximately 240 KB, a 2.1$\times$ reduction that directly translates into smaller memory-die area and lower embodied carbon.

While Figure~\ref{fig:resnet50_ours_block} illustrates this behavior for ResNet50 at 7nm, we observed similar convergence patterns and CDP trends across all evaluated models, datasets, and technology nodes.

%% file: plots/ImageNet/imagenet_legend.pgf
\begingroup%
\makeatletter%
\begin{pgfpicture}%
\pgfpathrectangle{\pgfpointorigin}{\pgfqpoint{5.502244in}{0.356771in}}%
\pgfusepath{use as bounding box, clip}%
\begin{pgfscope}%
\pgfsetbuttcap%
\pgfsetmiterjoin%
\definecolor{currentfill}{rgb}{1.000000,1.000000,1.000000}%
\pgfsetfillcolor{currentfill}%
\pgfsetlinewidth{0.000000pt}%
\definecolor{currentstroke}{rgb}{1.000000,1.000000,1.000000}%
\pgfsetstrokecolor{currentstroke}%
\pgfsetdash{}{0pt}%
\pgfpathmoveto{\pgfqpoint{0.000000in}{0.000000in}}%
\pgfpathlineto{\pgfqpoint{5.502244in}{0.000000in}}%
\pgfpathlineto{\pgfqpoint{5.502244in}{0.356771in}}%
\pgfpathlineto{\pgfqpoint{0.000000in}{0.356771in}}%
\pgfpathlineto{\pgfqpoint{0.000000in}{0.000000in}}%
\pgfpathclose%
\pgfusepath{fill}%
\end{pgfscope}%
\begin{pgfscope}%
\pgfsetbuttcap%
\pgfsetmiterjoin%
\definecolor{currentfill}{rgb}{0.298039,0.447059,0.690196}%
\pgfsetfillcolor{currentfill}%
\pgfsetlinewidth{0.401500pt}%
\definecolor{currentstroke}{rgb}{0.000000,0.000000,0.000000}%
\pgfsetstrokecolor{currentstroke}%
\pgfsetdash{}{0pt}%
\pgfpathmoveto{\pgfqpoint{0.020000in}{0.272352in}}%
\pgfpathlineto{\pgfqpoint{0.242222in}{0.272352in}}%
\pgfpathlineto{\pgfqpoint{0.242222in}{0.350130in}}%
\pgfpathlineto{\pgfqpoint{0.020000in}{0.350130in}}%
\pgfpathlineto{\pgfqpoint{0.020000in}{0.272352in}}%
\pgfpathclose%
\pgfusepath{stroke,fill}%
\end{pgfscope}%
\begin{pgfscope}%
\definecolor{textcolor}{rgb}{0.000000,0.000000,0.000000}%
\pgfsetstrokecolor{textcolor}%
\pgfsetfillcolor{textcolor}%
\pgftext[x=0.264444in,y=0.272352in,left,base]{\color{textcolor}{\rmfamily\fontsize{8.000000}{9.600000}\selectfont\catcode`\^=\active\def^{\ifmmode\sp\else\^{}\fi}\catcode`\%=\active\def
\end{pgfscope}%
\begin{pgfscope}%
\pgfsetbuttcap%
\pgfsetmiterjoin%
\definecolor{currentfill}{rgb}{0.866667,0.517647,0.321569}%
\pgfsetfillcolor{currentfill}%
\pgfsetlinewidth{0.401500pt}%
\definecolor{currentstroke}{rgb}{0.000000,0.000000,0.000000}%
\pgfsetstrokecolor{currentstroke}%
\pgfsetdash{}{0pt}%
\pgfpathmoveto{\pgfqpoint{0.020000in}{0.148155in}}%
\pgfpathlineto{\pgfqpoint{0.242222in}{0.148155in}}%
\pgfpathlineto{\pgfqpoint{0.242222in}{0.225933in}}%
\pgfpathlineto{\pgfqpoint{0.020000in}{0.225933in}}%
\pgfpathlineto{\pgfqpoint{0.020000in}{0.148155in}}%
\pgfpathclose%
\pgfusepath{stroke,fill}%
\end{pgfscope}%
\begin{pgfscope}%
\definecolor{textcolor}{rgb}{0.000000,0.000000,0.000000}%
\pgfsetstrokecolor{textcolor}%
\pgfsetfillcolor{textcolor}%
\pgftext[x=0.264444in,y=0.148155in,left,base]{\color{textcolor}{\rmfamily\fontsize{8.000000}{9.600000}\selectfont\catcode`\^=\active\def^{\ifmmode\sp\else\^{}\fi}\catcode`\%=\active\def
\end{pgfscope}%
\begin{pgfscope}%
\pgfsetbuttcap%
\pgfsetmiterjoin%
\definecolor{currentfill}{rgb}{0.549020,0.337255,0.294118}%
\pgfsetfillcolor{currentfill}%
\pgfsetlinewidth{0.401500pt}%
\definecolor{currentstroke}{rgb}{0.000000,0.000000,0.000000}%
\pgfsetstrokecolor{currentstroke}%
\pgfsetdash{}{0pt}%
\pgfpathmoveto{\pgfqpoint{0.020000in}{0.022385in}}%
\pgfpathlineto{\pgfqpoint{0.242222in}{0.022385in}}%
\pgfpathlineto{\pgfqpoint{0.242222in}{0.100163in}}%
\pgfpathlineto{\pgfqpoint{0.020000in}{0.100163in}}%
\pgfpathlineto{\pgfqpoint{0.020000in}{0.022385in}}%
\pgfpathclose%
\pgfusepath{stroke,fill}%
\end{pgfscope}%
\begin{pgfscope}%
\definecolor{textcolor}{rgb}{0.000000,0.000000,0.000000}%
\pgfsetstrokecolor{textcolor}%
\pgfsetfillcolor{textcolor}%
\pgftext[x=0.264444in,y=0.022385in,left,base]{\color{textcolor}{\rmfamily\fontsize{8.000000}{9.600000}\selectfont\catcode`\^=\active\def^{\ifmmode\sp\else\^{}\fi}\catcode`\%=\active\def
\end{pgfscope}%
\begin{pgfscope}%
\pgfsetbuttcap%
\pgfsetmiterjoin%
\definecolor{currentfill}{rgb}{0.949020,0.839216,0.458824}%
\pgfsetfillcolor{currentfill}%
\pgfsetlinewidth{0.401500pt}%
\definecolor{currentstroke}{rgb}{0.000000,0.000000,0.000000}%
\pgfsetstrokecolor{currentstroke}%
\pgfsetdash{}{0pt}%
\pgfpathmoveto{\pgfqpoint{1.548300in}{0.272352in}}%
\pgfpathlineto{\pgfqpoint{1.770522in}{0.272352in}}%
\pgfpathlineto{\pgfqpoint{1.770522in}{0.350130in}}%
\pgfpathlineto{\pgfqpoint{1.548300in}{0.350130in}}%
\pgfpathlineto{\pgfqpoint{1.548300in}{0.272352in}}%
\pgfpathclose%
\pgfusepath{stroke,fill}%
\end{pgfscope}%
\begin{pgfscope}%
\definecolor{textcolor}{rgb}{0.000000,0.000000,0.000000}%
\pgfsetstrokecolor{textcolor}%
\pgfsetfillcolor{textcolor}%
\pgftext[x=1.792744in,y=0.272352in,left,base]{\color{textcolor}{\rmfamily\fontsize{8.000000}{9.600000}\selectfont\catcode`\^=\active\def^{\ifmmode\sp\else\^{}\fi}\catcode`\%=\active\def
\end{pgfscope}%
\begin{pgfscope}%
\pgfsetbuttcap%
\pgfsetmiterjoin%
\definecolor{currentfill}{rgb}{0.788235,0.588235,0.047059}%
\pgfsetfillcolor{currentfill}%
\pgfsetlinewidth{0.401500pt}%
\definecolor{currentstroke}{rgb}{0.000000,0.000000,0.000000}%
\pgfsetstrokecolor{currentstroke}%
\pgfsetdash{}{0pt}%
\pgfpathmoveto{\pgfqpoint{1.548300in}{0.148155in}}%
\pgfpathlineto{\pgfqpoint{1.770522in}{0.148155in}}%
\pgfpathlineto{\pgfqpoint{1.770522in}{0.225933in}}%
\pgfpathlineto{\pgfqpoint{1.548300in}{0.225933in}}%
\pgfpathlineto{\pgfqpoint{1.548300in}{0.148155in}}%
\pgfpathclose%
\pgfusepath{stroke,fill}%
\end{pgfscope}%
\begin{pgfscope}%
\definecolor{textcolor}{rgb}{0.000000,0.000000,0.000000}%
\pgfsetstrokecolor{textcolor}%
\pgfsetfillcolor{textcolor}%
\pgftext[x=1.792744in,y=0.148155in,left,base]{\color{textcolor}{\rmfamily\fontsize{8.000000}{9.600000}\selectfont\catcode`\^=\active\def^{\ifmmode\sp\else\^{}\fi}\catcode`\%=\active\def
\end{pgfscope}%
\begin{pgfscope}%
\pgfsetbuttcap%
\pgfsetmiterjoin%
\definecolor{currentfill}{rgb}{0.701961,0.615686,0.858824}%
\pgfsetfillcolor{currentfill}%
\pgfsetlinewidth{0.401500pt}%
\definecolor{currentstroke}{rgb}{0.000000,0.000000,0.000000}%
\pgfsetstrokecolor{currentstroke}%
\pgfsetdash{}{0pt}%
\pgfpathmoveto{\pgfqpoint{3.102950in}{0.272352in}}%
\pgfpathlineto{\pgfqpoint{3.325172in}{0.272352in}}%
\pgfpathlineto{\pgfqpoint{3.325172in}{0.350130in}}%
\pgfpathlineto{\pgfqpoint{3.102950in}{0.350130in}}%
\pgfpathlineto{\pgfqpoint{3.102950in}{0.272352in}}%
\pgfpathclose%
\pgfusepath{stroke,fill}%
\end{pgfscope}%
\begin{pgfscope}%
\definecolor{textcolor}{rgb}{0.000000,0.000000,0.000000}%
\pgfsetstrokecolor{textcolor}%
\pgfsetfillcolor{textcolor}%
\pgftext[x=3.347394in,y=0.272352in,left,base]{\color{textcolor}{\rmfamily\fontsize{8.000000}{9.600000}\selectfont\catcode`\^=\active\def^{\ifmmode\sp\else\^{}\fi}\catcode`\%=\active\def
\end{pgfscope}%
\begin{pgfscope}%
\pgfsetbuttcap%
\pgfsetmiterjoin%
\definecolor{currentfill}{rgb}{0.290196,0.180392,0.478431}%
\pgfsetfillcolor{currentfill}%
\pgfsetlinewidth{0.401500pt}%
\definecolor{currentstroke}{rgb}{0.000000,0.000000,0.000000}%
\pgfsetstrokecolor{currentstroke}%
\pgfsetdash{}{0pt}%
\pgfpathmoveto{\pgfqpoint{3.102950in}{0.146582in}}%
\pgfpathlineto{\pgfqpoint{3.325172in}{0.146582in}}%
\pgfpathlineto{\pgfqpoint{3.325172in}{0.224360in}}%
\pgfpathlineto{\pgfqpoint{3.102950in}{0.224360in}}%
\pgfpathlineto{\pgfqpoint{3.102950in}{0.146582in}}%
\pgfpathclose%
\pgfusepath{stroke,fill}%
\end{pgfscope}%
\begin{pgfscope}%
\definecolor{textcolor}{rgb}{0.000000,0.000000,0.000000}%
\pgfsetstrokecolor{textcolor}%
\pgfsetfillcolor{textcolor}%
\pgftext[x=3.347394in,y=0.146582in,left,base]{\color{textcolor}{\rmfamily\fontsize{8.000000}{9.600000}\selectfont\catcode`\^=\active\def^{\ifmmode\sp\else\^{}\fi}\catcode`\%=\active\def
\end{pgfscope}%
\begin{pgfscope}%
\pgfsetbuttcap%
\pgfsetmiterjoin%
\definecolor{currentfill}{rgb}{0.560784,0.850980,0.478431}%
\pgfsetfillcolor{currentfill}%
\pgfsetlinewidth{0.401500pt}%
\definecolor{currentstroke}{rgb}{0.000000,0.000000,0.000000}%
\pgfsetstrokecolor{currentstroke}%
\pgfsetdash{}{0pt}%
\pgfpathmoveto{\pgfqpoint{4.710300in}{0.272352in}}%
\pgfpathlineto{\pgfqpoint{4.932522in}{0.272352in}}%
\pgfpathlineto{\pgfqpoint{4.932522in}{0.350130in}}%
\pgfpathlineto{\pgfqpoint{4.710300in}{0.350130in}}%
\pgfpathlineto{\pgfqpoint{4.710300in}{0.272352in}}%
\pgfpathclose%
\pgfusepath{stroke,fill}%
\end{pgfscope}%
\begin{pgfscope}%
\definecolor{textcolor}{rgb}{0.000000,0.000000,0.000000}%
\pgfsetstrokecolor{textcolor}%
\pgfsetfillcolor{textcolor}%
\pgftext[x=4.954744in,y=0.272352in,left,base]{\color{textcolor}{\rmfamily\fontsize{8.000000}{9.600000}\selectfont\catcode`\^=\active\def^{\ifmmode\sp\else\^{}\fi}\catcode`\%=\active\def
\end{pgfscope}%
\begin{pgfscope}%
\pgfsetbuttcap%
\pgfsetmiterjoin%
\definecolor{currentfill}{rgb}{0.082353,0.360784,0.200000}%
\pgfsetfillcolor{currentfill}%
\pgfsetlinewidth{0.401500pt}%
\definecolor{currentstroke}{rgb}{0.000000,0.000000,0.000000}%
\pgfsetstrokecolor{currentstroke}%
\pgfsetdash{}{0pt}%
\pgfpathmoveto{\pgfqpoint{4.710300in}{0.148155in}}%
\pgfpathlineto{\pgfqpoint{4.932522in}{0.148155in}}%
\pgfpathlineto{\pgfqpoint{4.932522in}{0.225933in}}%
\pgfpathlineto{\pgfqpoint{4.710300in}{0.225933in}}%
\pgfpathlineto{\pgfqpoint{4.710300in}{0.148155in}}%
\pgfpathclose%
\pgfusepath{stroke,fill}%
\end{pgfscope}%
\begin{pgfscope}%
\definecolor{textcolor}{rgb}{0.000000,0.000000,0.000000}%
\pgfsetstrokecolor{textcolor}%
\pgfsetfillcolor{textcolor}%
\pgftext[x=4.954744in,y=0.148155in,left,base]{\color{textcolor}{\rmfamily\fontsize{8.000000}{9.600000}\selectfont\catcode`\^=\active\def^{\ifmmode\sp\else\^{}\fi}\catcode`\%=\active\def
\end{pgfscope}%
\begin{pgfscope}%
\pgfsetbuttcap%
\pgfsetmiterjoin%
\definecolor{currentfill}{rgb}{0.560784,0.850980,0.478431}%
\pgfsetfillcolor{currentfill}%
\pgfsetlinewidth{0.401500pt}%
\definecolor{currentstroke}{rgb}{0.000000,0.000000,0.000000}%
\pgfsetstrokecolor{currentstroke}%
\pgfsetdash{}{0pt}%
\pgfpathmoveto{\pgfqpoint{4.710300in}{0.272352in}}%
\pgfpathlineto{\pgfqpoint{4.932522in}{0.272352in}}%
\pgfpathlineto{\pgfqpoint{4.932522in}{0.350130in}}%
\pgfpathlineto{\pgfqpoint{4.710300in}{0.350130in}}%
\pgfpathlineto{\pgfqpoint{4.710300in}{0.272352in}}%
\pgfpathclose%
\pgfusepath{stroke,fill}%
\end{pgfscope}%
\begin{pgfscope}%
\definecolor{textcolor}{rgb}{0.000000,0.000000,0.000000}%
\pgfsetstrokecolor{textcolor}%
\pgfsetfillcolor{textcolor}%
\pgftext[x=4.954744in,y=0.272352in,left,base]{\color{textcolor}{\rmfamily\fontsize{8.000000}{9.600000}\selectfont\catcode`\^=\active\def^{\ifmmode\sp\else\^{}\fi}\catcode`\%=\active\def
\end{pgfscope}%
\begin{pgfscope}%
\pgfsetbuttcap%
\pgfsetmiterjoin%
\definecolor{currentfill}{rgb}{0.082353,0.360784,0.200000}%
\pgfsetfillcolor{currentfill}%
\pgfsetlinewidth{0.401500pt}%
\definecolor{currentstroke}{rgb}{0.000000,0.000000,0.000000}%
\pgfsetstrokecolor{currentstroke}%
\pgfsetdash{}{0pt}%
\pgfpathmoveto{\pgfqpoint{4.710300in}{0.148155in}}%
\pgfpathlineto{\pgfqpoint{4.932522in}{0.148155in}}%
\pgfpathlineto{\pgfqpoint{4.932522in}{0.225933in}}%
\pgfpathlineto{\pgfqpoint{4.710300in}{0.225933in}}%
\pgfpathlineto{\pgfqpoint{4.710300in}{0.148155in}}%
\pgfpathclose%
\pgfusepath{stroke,fill}%
\end{pgfscope}%
\begin{pgfscope}%
\definecolor{textcolor}{rgb}{0.000000,0.000000,0.000000}%
\pgfsetstrokecolor{textcolor}%
\pgfsetfillcolor{textcolor}%
\pgftext[x=4.954744in,y=0.148155in,left,base]{\color{textcolor}{\rmfamily\fontsize{8.000000}{9.600000}\selectfont\catcode`\^=\active\def^{\ifmmode\sp\else\^{}\fi}\catcode`\%=\active\def
\end{pgfscope}%
\end{pgfpicture}%
\makeatother%
\endgroup%

%% file: plots/ESC_50/esc50_legend.pgf
\begingroup%
\makeatletter%
\begin{pgfpicture}%
\pgfpathrectangle{\pgfpointorigin}{\pgfqpoint{5.502244in}{0.356771in}}%
\pgfusepath{use as bounding box, clip}%
\begin{pgfscope}%
\pgfsetbuttcap%
\pgfsetmiterjoin%
\definecolor{currentfill}{rgb}{1.000000,1.000000,1.000000}%
\pgfsetfillcolor{currentfill}%
\pgfsetlinewidth{0.000000pt}%
\definecolor{currentstroke}{rgb}{1.000000,1.000000,1.000000}%
\pgfsetstrokecolor{currentstroke}%
\pgfsetdash{}{0pt}%
\pgfpathmoveto{\pgfqpoint{0.000000in}{0.000000in}}%
\pgfpathlineto{\pgfqpoint{5.502244in}{0.000000in}}%
\pgfpathlineto{\pgfqpoint{5.502244in}{0.356771in}}%
\pgfpathlineto{\pgfqpoint{0.000000in}{0.356771in}}%
\pgfpathlineto{\pgfqpoint{0.000000in}{0.000000in}}%
\pgfpathclose%
\pgfusepath{fill}%
\end{pgfscope}%
\begin{pgfscope}%
\pgfsetbuttcap%
\pgfsetmiterjoin%
\definecolor{currentfill}{rgb}{0.298039,0.447059,0.690196}%
\pgfsetfillcolor{currentfill}%
\pgfsetlinewidth{0.401500pt}%
\definecolor{currentstroke}{rgb}{0.000000,0.000000,0.000000}%
\pgfsetstrokecolor{currentstroke}%
\pgfsetdash{}{0pt}%
\pgfpathmoveto{\pgfqpoint{0.020000in}{0.272352in}}%
\pgfpathlineto{\pgfqpoint{0.242222in}{0.272352in}}%
\pgfpathlineto{\pgfqpoint{0.242222in}{0.350130in}}%
\pgfpathlineto{\pgfqpoint{0.020000in}{0.350130in}}%
\pgfpathlineto{\pgfqpoint{0.020000in}{0.272352in}}%
\pgfpathclose%
\pgfusepath{stroke,fill}%
\end{pgfscope}%
\begin{pgfscope}%
\definecolor{textcolor}{rgb}{0.000000,0.000000,0.000000}%
\pgfsetstrokecolor{textcolor}%
\pgfsetfillcolor{textcolor}%
\pgftext[x=0.264444in,y=0.272352in,left,base]{\color{textcolor}{\rmfamily\fontsize{8.000000}{9.600000}\selectfont\catcode`\^=\active\def^{\ifmmode\sp\else\^{}\fi}\catcode`\%=\active\def
\end{pgfscope}%
\begin{pgfscope}%
\pgfsetbuttcap%
\pgfsetmiterjoin%
\definecolor{currentfill}{rgb}{0.866667,0.517647,0.321569}%
\pgfsetfillcolor{currentfill}%
\pgfsetlinewidth{0.401500pt}%
\definecolor{currentstroke}{rgb}{0.000000,0.000000,0.000000}%
\pgfsetstrokecolor{currentstroke}%
\pgfsetdash{}{0pt}%
\pgfpathmoveto{\pgfqpoint{0.020000in}{0.148155in}}%
\pgfpathlineto{\pgfqpoint{0.242222in}{0.148155in}}%
\pgfpathlineto{\pgfqpoint{0.242222in}{0.225933in}}%
\pgfpathlineto{\pgfqpoint{0.020000in}{0.225933in}}%
\pgfpathlineto{\pgfqpoint{0.020000in}{0.148155in}}%
\pgfpathclose%
\pgfusepath{stroke,fill}%
\end{pgfscope}%
\begin{pgfscope}%
\definecolor{textcolor}{rgb}{0.000000,0.000000,0.000000}%
\pgfsetstrokecolor{textcolor}%
\pgfsetfillcolor{textcolor}%
\pgftext[x=0.264444in,y=0.148155in,left,base]{\color{textcolor}{\rmfamily\fontsize{8.000000}{9.600000}\selectfont\catcode`\^=\active\def^{\ifmmode\sp\else\^{}\fi}\catcode`\%=\active\def
\end{pgfscope}%
\begin{pgfscope}%
\pgfsetbuttcap%
\pgfsetmiterjoin%
\definecolor{currentfill}{rgb}{0.549020,0.337255,0.294118}%
\pgfsetfillcolor{currentfill}%
\pgfsetlinewidth{0.401500pt}%
\definecolor{currentstroke}{rgb}{0.000000,0.000000,0.000000}%
\pgfsetstrokecolor{currentstroke}%
\pgfsetdash{}{0pt}%
\pgfpathmoveto{\pgfqpoint{0.020000in}{0.022385in}}%
\pgfpathlineto{\pgfqpoint{0.242222in}{0.022385in}}%
\pgfpathlineto{\pgfqpoint{0.242222in}{0.100163in}}%
\pgfpathlineto{\pgfqpoint{0.020000in}{0.100163in}}%
\pgfpathlineto{\pgfqpoint{0.020000in}{0.022385in}}%
\pgfpathclose%
\pgfusepath{stroke,fill}%
\end{pgfscope}%
\begin{pgfscope}%
\definecolor{textcolor}{rgb}{0.000000,0.000000,0.000000}%
\pgfsetstrokecolor{textcolor}%
\pgfsetfillcolor{textcolor}%
\pgftext[x=0.264444in,y=0.022385in,left,base]{\color{textcolor}{\rmfamily\fontsize{8.000000}{9.600000}\selectfont\catcode`\^=\active\def^{\ifmmode\sp\else\^{}\fi}\catcode`\%=\active\def
\end{pgfscope}%
\begin{pgfscope}%
\pgfsetbuttcap%
\pgfsetmiterjoin%
\definecolor{currentfill}{rgb}{0.949020,0.839216,0.458824}%
\pgfsetfillcolor{currentfill}%
\pgfsetlinewidth{0.401500pt}%
\definecolor{currentstroke}{rgb}{0.000000,0.000000,0.000000}%
\pgfsetstrokecolor{currentstroke}%
\pgfsetdash{}{0pt}%
\pgfpathmoveto{\pgfqpoint{1.548300in}{0.272352in}}%
\pgfpathlineto{\pgfqpoint{1.770522in}{0.272352in}}%
\pgfpathlineto{\pgfqpoint{1.770522in}{0.350130in}}%
\pgfpathlineto{\pgfqpoint{1.548300in}{0.350130in}}%
\pgfpathlineto{\pgfqpoint{1.548300in}{0.272352in}}%
\pgfpathclose%
\pgfusepath{stroke,fill}%
\end{pgfscope}%
\begin{pgfscope}%
\definecolor{textcolor}{rgb}{0.000000,0.000000,0.000000}%
\pgfsetstrokecolor{textcolor}%
\pgfsetfillcolor{textcolor}%
\pgftext[x=1.792744in,y=0.272352in,left,base]{\color{textcolor}{\rmfamily\fontsize{8.000000}{9.600000}\selectfont\catcode`\^=\active\def^{\ifmmode\sp\else\^{}\fi}\catcode`\%=\active\def
\end{pgfscope}%
\begin{pgfscope}%
\pgfsetbuttcap%
\pgfsetmiterjoin%
\definecolor{currentfill}{rgb}{0.788235,0.588235,0.047059}%
\pgfsetfillcolor{currentfill}%
\pgfsetlinewidth{0.401500pt}%
\definecolor{currentstroke}{rgb}{0.000000,0.000000,0.000000}%
\pgfsetstrokecolor{currentstroke}%
\pgfsetdash{}{0pt}%
\pgfpathmoveto{\pgfqpoint{1.548300in}{0.148155in}}%
\pgfpathlineto{\pgfqpoint{1.770522in}{0.148155in}}%
\pgfpathlineto{\pgfqpoint{1.770522in}{0.225933in}}%
\pgfpathlineto{\pgfqpoint{1.548300in}{0.225933in}}%
\pgfpathlineto{\pgfqpoint{1.548300in}{0.148155in}}%
\pgfpathclose%
\pgfusepath{stroke,fill}%
\end{pgfscope}%
\begin{pgfscope}%
\definecolor{textcolor}{rgb}{0.000000,0.000000,0.000000}%
\pgfsetstrokecolor{textcolor}%
\pgfsetfillcolor{textcolor}%
\pgftext[x=1.792744in,y=0.148155in,left,base]{\color{textcolor}{\rmfamily\fontsize{8.000000}{9.600000}\selectfont\catcode`\^=\active\def^{\ifmmode\sp\else\^{}\fi}\catcode`\%=\active\def
\end{pgfscope}%
\begin{pgfscope}%
\pgfsetbuttcap%
\pgfsetmiterjoin%
\definecolor{currentfill}{rgb}{0.701961,0.615686,0.858824}%
\pgfsetfillcolor{currentfill}%
\pgfsetlinewidth{0.401500pt}%
\definecolor{currentstroke}{rgb}{0.000000,0.000000,0.000000}%
\pgfsetstrokecolor{currentstroke}%
\pgfsetdash{}{0pt}%
\pgfpathmoveto{\pgfqpoint{3.102950in}{0.272352in}}%
\pgfpathlineto{\pgfqpoint{3.325172in}{0.272352in}}%
\pgfpathlineto{\pgfqpoint{3.325172in}{0.350130in}}%
\pgfpathlineto{\pgfqpoint{3.102950in}{0.350130in}}%
\pgfpathlineto{\pgfqpoint{3.102950in}{0.272352in}}%
\pgfpathclose%
\pgfusepath{stroke,fill}%
\end{pgfscope}%
\begin{pgfscope}%
\definecolor{textcolor}{rgb}{0.000000,0.000000,0.000000}%
\pgfsetstrokecolor{textcolor}%
\pgfsetfillcolor{textcolor}%
\pgftext[x=3.347394in,y=0.272352in,left,base]{\color{textcolor}{\rmfamily\fontsize{8.000000}{9.600000}\selectfont\catcode`\^=\active\def^{\ifmmode\sp\else\^{}\fi}\catcode`\%=\active\def
\end{pgfscope}%
\begin{pgfscope}%
\pgfsetbuttcap%
\pgfsetmiterjoin%
\definecolor{currentfill}{rgb}{0.290196,0.180392,0.478431}%
\pgfsetfillcolor{currentfill}%
\pgfsetlinewidth{0.401500pt}%
\definecolor{currentstroke}{rgb}{0.000000,0.000000,0.000000}%
\pgfsetstrokecolor{currentstroke}%
\pgfsetdash{}{0pt}%
\pgfpathmoveto{\pgfqpoint{3.102950in}{0.146582in}}%
\pgfpathlineto{\pgfqpoint{3.325172in}{0.146582in}}%
\pgfpathlineto{\pgfqpoint{3.325172in}{0.224360in}}%
\pgfpathlineto{\pgfqpoint{3.102950in}{0.224360in}}%
\pgfpathlineto{\pgfqpoint{3.102950in}{0.146582in}}%
\pgfpathclose%
\pgfusepath{stroke,fill}%
\end{pgfscope}%
\begin{pgfscope}%
\definecolor{textcolor}{rgb}{0.000000,0.000000,0.000000}%
\pgfsetstrokecolor{textcolor}%
\pgfsetfillcolor{textcolor}%
\pgftext[x=3.347394in,y=0.146582in,left,base]{\color{textcolor}{\rmfamily\fontsize{8.000000}{9.600000}\selectfont\catcode`\^=\active\def^{\ifmmode\sp\else\^{}\fi}\catcode`\%=\active\def
\end{pgfscope}%
\begin{pgfscope}%
\pgfsetbuttcap%
\pgfsetmiterjoin%
\definecolor{currentfill}{rgb}{0.560784,0.850980,0.478431}%
\pgfsetfillcolor{currentfill}%
\pgfsetlinewidth{0.401500pt}%
\definecolor{currentstroke}{rgb}{0.000000,0.000000,0.000000}%
\pgfsetstrokecolor{currentstroke}%
\pgfsetdash{}{0pt}%
\pgfpathmoveto{\pgfqpoint{4.710300in}{0.272352in}}%
\pgfpathlineto{\pgfqpoint{4.932522in}{0.272352in}}%
\pgfpathlineto{\pgfqpoint{4.932522in}{0.350130in}}%
\pgfpathlineto{\pgfqpoint{4.710300in}{0.350130in}}%
\pgfpathlineto{\pgfqpoint{4.710300in}{0.272352in}}%
\pgfpathclose%
\pgfusepath{stroke,fill}%
\end{pgfscope}%
\begin{pgfscope}%
\definecolor{textcolor}{rgb}{0.000000,0.000000,0.000000}%
\pgfsetstrokecolor{textcolor}%
\pgfsetfillcolor{textcolor}%
\pgftext[x=4.954744in,y=0.272352in,left,base]{\color{textcolor}{\rmfamily\fontsize{8.000000}{9.600000}\selectfont\catcode`\^=\active\def^{\ifmmode\sp\else\^{}\fi}\catcode`\%=\active\def
\end{pgfscope}%
\begin{pgfscope}%
\pgfsetbuttcap%
\pgfsetmiterjoin%
\definecolor{currentfill}{rgb}{0.082353,0.360784,0.200000}%
\pgfsetfillcolor{currentfill}%
\pgfsetlinewidth{0.401500pt}%
\definecolor{currentstroke}{rgb}{0.000000,0.000000,0.000000}%
\pgfsetstrokecolor{currentstroke}%
\pgfsetdash{}{0pt}%
\pgfpathmoveto{\pgfqpoint{4.710300in}{0.148155in}}%
\pgfpathlineto{\pgfqpoint{4.932522in}{0.148155in}}%
\pgfpathlineto{\pgfqpoint{4.932522in}{0.225933in}}%
\pgfpathlineto{\pgfqpoint{4.710300in}{0.225933in}}%
\pgfpathlineto{\pgfqpoint{4.710300in}{0.148155in}}%
\pgfpathclose%
\pgfusepath{stroke,fill}%
\end{pgfscope}%
\begin{pgfscope}%
\definecolor{textcolor}{rgb}{0.000000,0.000000,0.000000}%
\pgfsetstrokecolor{textcolor}%
\pgfsetfillcolor{textcolor}%
\pgftext[x=4.954744in,y=0.148155in,left,base]{\color{textcolor}{\rmfamily\fontsize{8.000000}{9.600000}\selectfont\catcode`\^=\active\def^{\ifmmode\sp\else\^{}\fi}\catcode`\%=\active\def
\end{pgfscope}%
\begin{pgfscope}%
\pgfsetbuttcap%
\pgfsetmiterjoin%
\definecolor{currentfill}{rgb}{0.560784,0.850980,0.478431}%
\pgfsetfillcolor{currentfill}%
\pgfsetlinewidth{0.401500pt}%
\definecolor{currentstroke}{rgb}{0.000000,0.000000,0.000000}%
\pgfsetstrokecolor{currentstroke}%
\pgfsetdash{}{0pt}%
\pgfpathmoveto{\pgfqpoint{4.710300in}{0.272352in}}%
\pgfpathlineto{\pgfqpoint{4.932522in}{0.272352in}}%
\pgfpathlineto{\pgfqpoint{4.932522in}{0.350130in}}%
\pgfpathlineto{\pgfqpoint{4.710300in}{0.350130in}}%
\pgfpathlineto{\pgfqpoint{4.710300in}{0.272352in}}%
\pgfpathclose%
\pgfusepath{stroke,fill}%
\end{pgfscope}%
\begin{pgfscope}%
\definecolor{textcolor}{rgb}{0.000000,0.000000,0.000000}%
\pgfsetstrokecolor{textcolor}%
\pgfsetfillcolor{textcolor}%
\pgftext[x=4.954744in,y=0.272352in,left,base]{\color{textcolor}{\rmfamily\fontsize{8.000000}{9.600000}\selectfont\catcode`\^=\active\def^{\ifmmode\sp\else\^{}\fi}\catcode`\%=\active\def
\end{pgfscope}%
\begin{pgfscope}%
\pgfsetbuttcap%
\pgfsetmiterjoin%
\definecolor{currentfill}{rgb}{0.082353,0.360784,0.200000}%
\pgfsetfillcolor{currentfill}%
\pgfsetlinewidth{0.401500pt}%
\definecolor{currentstroke}{rgb}{0.000000,0.000000,0.000000}%
\pgfsetstrokecolor{currentstroke}%
\pgfsetdash{}{0pt}%
\pgfpathmoveto{\pgfqpoint{4.710300in}{0.148155in}}%
\pgfpathlineto{\pgfqpoint{4.932522in}{0.148155in}}%
\pgfpathlineto{\pgfqpoint{4.932522in}{0.225933in}}%
\pgfpathlineto{\pgfqpoint{4.710300in}{0.225933in}}%
\pgfpathlineto{\pgfqpoint{4.710300in}{0.148155in}}%
\pgfpathclose%
\pgfusepath{stroke,fill}%
\end{pgfscope}%
\begin{pgfscope}%
\definecolor{textcolor}{rgb}{0.000000,0.000000,0.000000}%
\pgfsetstrokecolor{textcolor}%
\pgfsetfillcolor{textcolor}%
\pgftext[x=4.954744in,y=0.148155in,left,base]{\color{textcolor}{\rmfamily\fontsize{8.000000}{9.600000}\selectfont\catcode`\^=\active\def^{\ifmmode\sp\else\^{}\fi}\catcode`\%=\active\def
\end{pgfscope}%
\end{pgfpicture}%
\makeatother%
\endgroup%

%% file: plots/convergence/gbuf_convergence.pgf
\begingroup%
\makeatletter%
\begin{pgfpicture}%
\pgfpathrectangle{\pgfpointorigin}{\pgfqpoint{5.392029in}{2.201364in}}%
\pgfusepath{use as bounding box, clip}%
\begin{pgfscope}%
\pgfsetbuttcap%
\pgfsetmiterjoin%
\definecolor{currentfill}{rgb}{1.000000,1.000000,1.000000}%
\pgfsetfillcolor{currentfill}%
\pgfsetlinewidth{0.000000pt}%
\definecolor{currentstroke}{rgb}{1.000000,1.000000,1.000000}%
\pgfsetstrokecolor{currentstroke}%
\pgfsetdash{}{0pt}%
\pgfpathmoveto{\pgfqpoint{0.000000in}{0.000000in}}%
\pgfpathlineto{\pgfqpoint{5.392029in}{0.000000in}}%
\pgfpathlineto{\pgfqpoint{5.392029in}{2.201364in}}%
\pgfpathlineto{\pgfqpoint{0.000000in}{2.201364in}}%
\pgfpathlineto{\pgfqpoint{0.000000in}{0.000000in}}%
\pgfpathclose%
\pgfusepath{fill}%
\end{pgfscope}%
\begin{pgfscope}%
\pgfsetbuttcap%
\pgfsetmiterjoin%
\definecolor{currentfill}{rgb}{1.000000,1.000000,1.000000}%
\pgfsetfillcolor{currentfill}%
\pgfsetlinewidth{0.000000pt}%
\definecolor{currentstroke}{rgb}{0.000000,0.000000,0.000000}%
\pgfsetstrokecolor{currentstroke}%
\pgfsetstrokeopacity{0.000000}%
\pgfsetdash{}{0pt}%
\pgfpathmoveto{\pgfqpoint{0.579373in}{0.435316in}}%
\pgfpathlineto{\pgfqpoint{5.392029in}{0.435316in}}%
\pgfpathlineto{\pgfqpoint{5.392029in}{1.961999in}}%
\pgfpathlineto{\pgfqpoint{0.579373in}{1.961999in}}%
\pgfpathlineto{\pgfqpoint{0.579373in}{0.435316in}}%
\pgfpathclose%
\pgfusepath{fill}%
\end{pgfscope}%
\begin{pgfscope}%
\pgfpathrectangle{\pgfqpoint{0.579373in}{0.435316in}}{\pgfqpoint{4.812656in}{1.526683in}}%
\pgfusepath{clip}%
\pgfsetbuttcap%
\pgfsetroundjoin%
\definecolor{currentfill}{rgb}{0.101961,0.596078,0.313725}%
\pgfsetfillcolor{currentfill}%
\pgfsetfillopacity{0.150000}%
\pgfsetlinewidth{1.003750pt}%
\definecolor{currentstroke}{rgb}{0.101961,0.596078,0.313725}%
\pgfsetstrokecolor{currentstroke}%
\pgfsetstrokeopacity{0.150000}%
\pgfsetdash{}{0pt}%
\pgfsys@defobject{currentmarker}{\pgfqpoint{4.717357in}{0.740652in}}{\pgfqpoint{5.167138in}{1.100555in}}{%
\pgfpathmoveto{\pgfqpoint{4.717357in}{1.100555in}}%
\pgfpathlineto{\pgfqpoint{4.717357in}{0.902494in}}%
\pgfpathlineto{\pgfqpoint{4.762336in}{0.902494in}}%
\pgfpathlineto{\pgfqpoint{4.807314in}{0.819595in}}%
\pgfpathlineto{\pgfqpoint{4.852292in}{0.819595in}}%
\pgfpathlineto{\pgfqpoint{4.897270in}{0.749622in}}%
\pgfpathlineto{\pgfqpoint{4.942248in}{0.749622in}}%
\pgfpathlineto{\pgfqpoint{4.987226in}{0.749622in}}%
\pgfpathlineto{\pgfqpoint{5.032204in}{0.743884in}}%
\pgfpathlineto{\pgfqpoint{5.077182in}{0.743884in}}%
\pgfpathlineto{\pgfqpoint{5.122160in}{0.740652in}}%
\pgfpathlineto{\pgfqpoint{5.167138in}{0.740652in}}%
\pgfpathlineto{\pgfqpoint{5.167138in}{1.071434in}}%
\pgfpathlineto{\pgfqpoint{5.167138in}{1.071434in}}%
\pgfpathlineto{\pgfqpoint{5.122160in}{1.071434in}}%
\pgfpathlineto{\pgfqpoint{5.077182in}{1.071434in}}%
\pgfpathlineto{\pgfqpoint{5.032204in}{1.071434in}}%
\pgfpathlineto{\pgfqpoint{4.987226in}{1.071434in}}%
\pgfpathlineto{\pgfqpoint{4.942248in}{1.090657in}}%
\pgfpathlineto{\pgfqpoint{4.897270in}{1.100555in}}%
\pgfpathlineto{\pgfqpoint{4.852292in}{1.100555in}}%
\pgfpathlineto{\pgfqpoint{4.807314in}{1.100555in}}%
\pgfpathlineto{\pgfqpoint{4.762336in}{1.100555in}}%
\pgfpathlineto{\pgfqpoint{4.717357in}{1.100555in}}%
\pgfpathlineto{\pgfqpoint{4.717357in}{1.100555in}}%
\pgfpathclose%
\pgfusepath{stroke,fill}%
}%
\begin{pgfscope}%
\pgfsys@transformshift{0.000000in}{0.000000in}%
\pgfsys@useobject{currentmarker}{}%
\end{pgfscope}%
\end{pgfscope}%
\begin{pgfscope}%
\pgfpathrectangle{\pgfqpoint{0.579373in}{0.435316in}}{\pgfqpoint{4.812656in}{1.526683in}}%
\pgfusepath{clip}%
\pgfsetbuttcap%
\pgfsetroundjoin%
\pgfsetlinewidth{0.401500pt}%
\definecolor{currentstroke}{rgb}{0.690196,0.690196,0.690196}%
\pgfsetstrokecolor{currentstroke}%
\pgfsetstrokeopacity{0.500000}%
\pgfsetdash{{0.400000pt}{0.660000pt}}{0.000000pt}%
\pgfpathmoveto{\pgfqpoint{0.669329in}{0.435316in}}%
\pgfpathlineto{\pgfqpoint{0.669329in}{1.961999in}}%
\pgfusepath{stroke}%
\end{pgfscope}%
\begin{pgfscope}%
\pgfsetbuttcap%
\pgfsetroundjoin%
\definecolor{currentfill}{rgb}{0.000000,0.000000,0.000000}%
\pgfsetfillcolor{currentfill}%
\pgfsetlinewidth{0.602250pt}%
\definecolor{currentstroke}{rgb}{0.000000,0.000000,0.000000}%
\pgfsetstrokecolor{currentstroke}%
\pgfsetdash{}{0pt}%
\pgfsys@defobject{currentmarker}{\pgfqpoint{0.000000in}{-0.034722in}}{\pgfqpoint{0.000000in}{0.000000in}}{%
\pgfpathmoveto{\pgfqpoint{0.000000in}{0.000000in}}%
\pgfpathlineto{\pgfqpoint{0.000000in}{-0.034722in}}%
\pgfusepath{stroke,fill}%
}%
\begin{pgfscope}%
\pgfsys@transformshift{0.669329in}{0.435316in}%
\pgfsys@useobject{currentmarker}{}%
\end{pgfscope}%
\end{pgfscope}%
\begin{pgfscope}%
\definecolor{textcolor}{rgb}{0.000000,0.000000,0.000000}%
\pgfsetstrokecolor{textcolor}%
\pgfsetfillcolor{textcolor}%
\pgftext[x=0.669329in,y=0.351983in,,top]{\color{textcolor}{\rmfamily\fontsize{9.500000}{11.400000}\selectfont\catcode`\^=\active\def^{\ifmmode\sp\else\^{}\fi}\catcode`\%=\active\def
\end{pgfscope}%
\begin{pgfscope}%
\pgfpathrectangle{\pgfqpoint{0.579373in}{0.435316in}}{\pgfqpoint{4.812656in}{1.526683in}}%
\pgfusepath{clip}%
\pgfsetbuttcap%
\pgfsetroundjoin%
\pgfsetlinewidth{0.401500pt}%
\definecolor{currentstroke}{rgb}{0.690196,0.690196,0.690196}%
\pgfsetstrokecolor{currentstroke}%
\pgfsetstrokeopacity{0.500000}%
\pgfsetdash{{0.400000pt}{0.660000pt}}{0.000000pt}%
\pgfpathmoveto{\pgfqpoint{1.568891in}{0.435316in}}%
\pgfpathlineto{\pgfqpoint{1.568891in}{1.961999in}}%
\pgfusepath{stroke}%
\end{pgfscope}%
\begin{pgfscope}%
\pgfsetbuttcap%
\pgfsetroundjoin%
\definecolor{currentfill}{rgb}{0.000000,0.000000,0.000000}%
\pgfsetfillcolor{currentfill}%
\pgfsetlinewidth{0.602250pt}%
\definecolor{currentstroke}{rgb}{0.000000,0.000000,0.000000}%
\pgfsetstrokecolor{currentstroke}%
\pgfsetdash{}{0pt}%
\pgfsys@defobject{currentmarker}{\pgfqpoint{0.000000in}{-0.034722in}}{\pgfqpoint{0.000000in}{0.000000in}}{%
\pgfpathmoveto{\pgfqpoint{0.000000in}{0.000000in}}%
\pgfpathlineto{\pgfqpoint{0.000000in}{-0.034722in}}%
\pgfusepath{stroke,fill}%
}%
\begin{pgfscope}%
\pgfsys@transformshift{1.568891in}{0.435316in}%
\pgfsys@useobject{currentmarker}{}%
\end{pgfscope}%
\end{pgfscope}%
\begin{pgfscope}%
\definecolor{textcolor}{rgb}{0.000000,0.000000,0.000000}%
\pgfsetstrokecolor{textcolor}%
\pgfsetfillcolor{textcolor}%
\pgftext[x=1.568891in,y=0.351983in,,top]{\color{textcolor}{\rmfamily\fontsize{9.500000}{11.400000}\selectfont\catcode`\^=\active\def^{\ifmmode\sp\else\^{}\fi}\catcode`\%=\active\def
\end{pgfscope}%
\begin{pgfscope}%
\pgfpathrectangle{\pgfqpoint{0.579373in}{0.435316in}}{\pgfqpoint{4.812656in}{1.526683in}}%
\pgfusepath{clip}%
\pgfsetbuttcap%
\pgfsetroundjoin%
\pgfsetlinewidth{0.401500pt}%
\definecolor{currentstroke}{rgb}{0.690196,0.690196,0.690196}%
\pgfsetstrokecolor{currentstroke}%
\pgfsetstrokeopacity{0.500000}%
\pgfsetdash{{0.400000pt}{0.660000pt}}{0.000000pt}%
\pgfpathmoveto{\pgfqpoint{2.468453in}{0.435316in}}%
\pgfpathlineto{\pgfqpoint{2.468453in}{1.961999in}}%
\pgfusepath{stroke}%
\end{pgfscope}%
\begin{pgfscope}%
\pgfsetbuttcap%
\pgfsetroundjoin%
\definecolor{currentfill}{rgb}{0.000000,0.000000,0.000000}%
\pgfsetfillcolor{currentfill}%
\pgfsetlinewidth{0.602250pt}%
\definecolor{currentstroke}{rgb}{0.000000,0.000000,0.000000}%
\pgfsetstrokecolor{currentstroke}%
\pgfsetdash{}{0pt}%
\pgfsys@defobject{currentmarker}{\pgfqpoint{0.000000in}{-0.034722in}}{\pgfqpoint{0.000000in}{0.000000in}}{%
\pgfpathmoveto{\pgfqpoint{0.000000in}{0.000000in}}%
\pgfpathlineto{\pgfqpoint{0.000000in}{-0.034722in}}%
\pgfusepath{stroke,fill}%
}%
\begin{pgfscope}%
\pgfsys@transformshift{2.468453in}{0.435316in}%
\pgfsys@useobject{currentmarker}{}%
\end{pgfscope}%
\end{pgfscope}%
\begin{pgfscope}%
\definecolor{textcolor}{rgb}{0.000000,0.000000,0.000000}%
\pgfsetstrokecolor{textcolor}%
\pgfsetfillcolor{textcolor}%
\pgftext[x=2.468453in,y=0.351983in,,top]{\color{textcolor}{\rmfamily\fontsize{9.500000}{11.400000}\selectfont\catcode`\^=\active\def^{\ifmmode\sp\else\^{}\fi}\catcode`\%=\active\def
\end{pgfscope}%
\begin{pgfscope}%
\pgfpathrectangle{\pgfqpoint{0.579373in}{0.435316in}}{\pgfqpoint{4.812656in}{1.526683in}}%
\pgfusepath{clip}%
\pgfsetbuttcap%
\pgfsetroundjoin%
\pgfsetlinewidth{0.401500pt}%
\definecolor{currentstroke}{rgb}{0.690196,0.690196,0.690196}%
\pgfsetstrokecolor{currentstroke}%
\pgfsetstrokeopacity{0.500000}%
\pgfsetdash{{0.400000pt}{0.660000pt}}{0.000000pt}%
\pgfpathmoveto{\pgfqpoint{3.368015in}{0.435316in}}%
\pgfpathlineto{\pgfqpoint{3.368015in}{1.961999in}}%
\pgfusepath{stroke}%
\end{pgfscope}%
\begin{pgfscope}%
\pgfsetbuttcap%
\pgfsetroundjoin%
\definecolor{currentfill}{rgb}{0.000000,0.000000,0.000000}%
\pgfsetfillcolor{currentfill}%
\pgfsetlinewidth{0.602250pt}%
\definecolor{currentstroke}{rgb}{0.000000,0.000000,0.000000}%
\pgfsetstrokecolor{currentstroke}%
\pgfsetdash{}{0pt}%
\pgfsys@defobject{currentmarker}{\pgfqpoint{0.000000in}{-0.034722in}}{\pgfqpoint{0.000000in}{0.000000in}}{%
\pgfpathmoveto{\pgfqpoint{0.000000in}{0.000000in}}%
\pgfpathlineto{\pgfqpoint{0.000000in}{-0.034722in}}%
\pgfusepath{stroke,fill}%
}%
\begin{pgfscope}%
\pgfsys@transformshift{3.368015in}{0.435316in}%
\pgfsys@useobject{currentmarker}{}%
\end{pgfscope}%
\end{pgfscope}%
\begin{pgfscope}%
\definecolor{textcolor}{rgb}{0.000000,0.000000,0.000000}%
\pgfsetstrokecolor{textcolor}%
\pgfsetfillcolor{textcolor}%
\pgftext[x=3.368015in,y=0.351983in,,top]{\color{textcolor}{\rmfamily\fontsize{9.500000}{11.400000}\selectfont\catcode`\^=\active\def^{\ifmmode\sp\else\^{}\fi}\catcode`\%=\active\def
\end{pgfscope}%
\begin{pgfscope}%
\pgfpathrectangle{\pgfqpoint{0.579373in}{0.435316in}}{\pgfqpoint{4.812656in}{1.526683in}}%
\pgfusepath{clip}%
\pgfsetbuttcap%
\pgfsetroundjoin%
\pgfsetlinewidth{0.401500pt}%
\definecolor{currentstroke}{rgb}{0.690196,0.690196,0.690196}%
\pgfsetstrokecolor{currentstroke}%
\pgfsetstrokeopacity{0.500000}%
\pgfsetdash{{0.400000pt}{0.660000pt}}{0.000000pt}%
\pgfpathmoveto{\pgfqpoint{4.267576in}{0.435316in}}%
\pgfpathlineto{\pgfqpoint{4.267576in}{1.961999in}}%
\pgfusepath{stroke}%
\end{pgfscope}%
\begin{pgfscope}%
\pgfsetbuttcap%
\pgfsetroundjoin%
\definecolor{currentfill}{rgb}{0.000000,0.000000,0.000000}%
\pgfsetfillcolor{currentfill}%
\pgfsetlinewidth{0.602250pt}%
\definecolor{currentstroke}{rgb}{0.000000,0.000000,0.000000}%
\pgfsetstrokecolor{currentstroke}%
\pgfsetdash{}{0pt}%
\pgfsys@defobject{currentmarker}{\pgfqpoint{0.000000in}{-0.034722in}}{\pgfqpoint{0.000000in}{0.000000in}}{%
\pgfpathmoveto{\pgfqpoint{0.000000in}{0.000000in}}%
\pgfpathlineto{\pgfqpoint{0.000000in}{-0.034722in}}%
\pgfusepath{stroke,fill}%
}%
\begin{pgfscope}%
\pgfsys@transformshift{4.267576in}{0.435316in}%
\pgfsys@useobject{currentmarker}{}%
\end{pgfscope}%
\end{pgfscope}%
\begin{pgfscope}%
\definecolor{textcolor}{rgb}{0.000000,0.000000,0.000000}%
\pgfsetstrokecolor{textcolor}%
\pgfsetfillcolor{textcolor}%
\pgftext[x=4.267576in,y=0.351983in,,top]{\color{textcolor}{\rmfamily\fontsize{9.500000}{11.400000}\selectfont\catcode`\^=\active\def^{\ifmmode\sp\else\^{}\fi}\catcode`\%=\active\def
\end{pgfscope}%
\begin{pgfscope}%
\pgfpathrectangle{\pgfqpoint{0.579373in}{0.435316in}}{\pgfqpoint{4.812656in}{1.526683in}}%
\pgfusepath{clip}%
\pgfsetbuttcap%
\pgfsetroundjoin%
\pgfsetlinewidth{0.401500pt}%
\definecolor{currentstroke}{rgb}{0.690196,0.690196,0.690196}%
\pgfsetstrokecolor{currentstroke}%
\pgfsetstrokeopacity{0.500000}%
\pgfsetdash{{0.400000pt}{0.660000pt}}{0.000000pt}%
\pgfpathmoveto{\pgfqpoint{5.167138in}{0.435316in}}%
\pgfpathlineto{\pgfqpoint{5.167138in}{1.961999in}}%
\pgfusepath{stroke}%
\end{pgfscope}%
\begin{pgfscope}%
\pgfsetbuttcap%
\pgfsetroundjoin%
\definecolor{currentfill}{rgb}{0.000000,0.000000,0.000000}%
\pgfsetfillcolor{currentfill}%
\pgfsetlinewidth{0.602250pt}%
\definecolor{currentstroke}{rgb}{0.000000,0.000000,0.000000}%
\pgfsetstrokecolor{currentstroke}%
\pgfsetdash{}{0pt}%
\pgfsys@defobject{currentmarker}{\pgfqpoint{0.000000in}{-0.034722in}}{\pgfqpoint{0.000000in}{0.000000in}}{%
\pgfpathmoveto{\pgfqpoint{0.000000in}{0.000000in}}%
\pgfpathlineto{\pgfqpoint{0.000000in}{-0.034722in}}%
\pgfusepath{stroke,fill}%
}%
\begin{pgfscope}%
\pgfsys@transformshift{5.167138in}{0.435316in}%
\pgfsys@useobject{currentmarker}{}%
\end{pgfscope}%
\end{pgfscope}%
\begin{pgfscope}%
\definecolor{textcolor}{rgb}{0.000000,0.000000,0.000000}%
\pgfsetstrokecolor{textcolor}%
\pgfsetfillcolor{textcolor}%
\pgftext[x=5.167138in,y=0.351983in,,top]{\color{textcolor}{\rmfamily\fontsize{9.500000}{11.400000}\selectfont\catcode`\^=\active\def^{\ifmmode\sp\else\^{}\fi}\catcode`\%=\active\def
\end{pgfscope}%
\begin{pgfscope}%
\definecolor{textcolor}{rgb}{0.000000,0.000000,0.000000}%
\pgfsetstrokecolor{textcolor}%
\pgfsetfillcolor{textcolor}%
\pgftext[x=2.985701in,y=0.176595in,,top]{\color{textcolor}{\rmfamily\fontsize{14.000000}{16.800000}\selectfont\catcode`\^=\active\def^{\ifmmode\sp\else\^{}\fi}\catcode`\%=\active\def
\end{pgfscope}%
\begin{pgfscope}%
\pgfpathrectangle{\pgfqpoint{0.579373in}{0.435316in}}{\pgfqpoint{4.812656in}{1.526683in}}%
\pgfusepath{clip}%
\pgfsetbuttcap%
\pgfsetroundjoin%
\pgfsetlinewidth{0.401500pt}%
\definecolor{currentstroke}{rgb}{0.690196,0.690196,0.690196}%
\pgfsetstrokecolor{currentstroke}%
\pgfsetstrokeopacity{0.500000}%
\pgfsetdash{{0.400000pt}{0.660000pt}}{0.000000pt}%
\pgfpathmoveto{\pgfqpoint{0.579373in}{0.435316in}}%
\pgfpathlineto{\pgfqpoint{5.392029in}{0.435316in}}%
\pgfusepath{stroke}%
\end{pgfscope}%
\begin{pgfscope}%
\pgfsetbuttcap%
\pgfsetroundjoin%
\definecolor{currentfill}{rgb}{0.000000,0.000000,0.000000}%
\pgfsetfillcolor{currentfill}%
\pgfsetlinewidth{0.602250pt}%
\definecolor{currentstroke}{rgb}{0.000000,0.000000,0.000000}%
\pgfsetstrokecolor{currentstroke}%
\pgfsetdash{}{0pt}%
\pgfsys@defobject{currentmarker}{\pgfqpoint{-0.034722in}{0.000000in}}{\pgfqpoint{-0.000000in}{0.000000in}}{%
\pgfpathmoveto{\pgfqpoint{-0.000000in}{0.000000in}}%
\pgfpathlineto{\pgfqpoint{-0.034722in}{0.000000in}}%
\pgfusepath{stroke,fill}%
}%
\begin{pgfscope}%
\pgfsys@transformshift{0.579373in}{0.435316in}%
\pgfsys@useobject{currentmarker}{}%
\end{pgfscope}%
\end{pgfscope}%
\begin{pgfscope}%
\definecolor{textcolor}{rgb}{0.000000,0.000000,0.000000}%
\pgfsetstrokecolor{textcolor}%
\pgfsetfillcolor{textcolor}%
\pgftext[x=0.430067in, y=0.389509in, left, base]{\color{textcolor}{\rmfamily\fontsize{9.500000}{11.400000}\selectfont\catcode`\^=\active\def^{\ifmmode\sp\else\^{}\fi}\catcode`\%=\active\def
\end{pgfscope}%
\begin{pgfscope}%
\pgfpathrectangle{\pgfqpoint{0.579373in}{0.435316in}}{\pgfqpoint{4.812656in}{1.526683in}}%
\pgfusepath{clip}%
\pgfsetbuttcap%
\pgfsetroundjoin%
\pgfsetlinewidth{0.401500pt}%
\definecolor{currentstroke}{rgb}{0.690196,0.690196,0.690196}%
\pgfsetstrokecolor{currentstroke}%
\pgfsetstrokeopacity{0.500000}%
\pgfsetdash{{0.400000pt}{0.660000pt}}{0.000000pt}%
\pgfpathmoveto{\pgfqpoint{0.579373in}{0.761008in}}%
\pgfpathlineto{\pgfqpoint{5.392029in}{0.761008in}}%
\pgfusepath{stroke}%
\end{pgfscope}%
\begin{pgfscope}%
\pgfsetbuttcap%
\pgfsetroundjoin%
\definecolor{currentfill}{rgb}{0.000000,0.000000,0.000000}%
\pgfsetfillcolor{currentfill}%
\pgfsetlinewidth{0.602250pt}%
\definecolor{currentstroke}{rgb}{0.000000,0.000000,0.000000}%
\pgfsetstrokecolor{currentstroke}%
\pgfsetdash{}{0pt}%
\pgfsys@defobject{currentmarker}{\pgfqpoint{-0.034722in}{0.000000in}}{\pgfqpoint{-0.000000in}{0.000000in}}{%
\pgfpathmoveto{\pgfqpoint{-0.000000in}{0.000000in}}%
\pgfpathlineto{\pgfqpoint{-0.034722in}{0.000000in}}%
\pgfusepath{stroke,fill}%
}%
\begin{pgfscope}%
\pgfsys@transformshift{0.579373in}{0.761008in}%
\pgfsys@useobject{currentmarker}{}%
\end{pgfscope}%
\end{pgfscope}%
\begin{pgfscope}%
\definecolor{textcolor}{rgb}{0.000000,0.000000,0.000000}%
\pgfsetstrokecolor{textcolor}%
\pgfsetfillcolor{textcolor}%
\pgftext[x=0.298123in, y=0.715201in, left, base]{\color{textcolor}{\rmfamily\fontsize{9.500000}{11.400000}\selectfont\catcode`\^=\active\def^{\ifmmode\sp\else\^{}\fi}\catcode`\%=\active\def
\end{pgfscope}%
\begin{pgfscope}%
\pgfpathrectangle{\pgfqpoint{0.579373in}{0.435316in}}{\pgfqpoint{4.812656in}{1.526683in}}%
\pgfusepath{clip}%
\pgfsetbuttcap%
\pgfsetroundjoin%
\pgfsetlinewidth{0.401500pt}%
\definecolor{currentstroke}{rgb}{0.690196,0.690196,0.690196}%
\pgfsetstrokecolor{currentstroke}%
\pgfsetstrokeopacity{0.500000}%
\pgfsetdash{{0.400000pt}{0.660000pt}}{0.000000pt}%
\pgfpathmoveto{\pgfqpoint{0.579373in}{1.086701in}}%
\pgfpathlineto{\pgfqpoint{5.392029in}{1.086701in}}%
\pgfusepath{stroke}%
\end{pgfscope}%
\begin{pgfscope}%
\pgfsetbuttcap%
\pgfsetroundjoin%
\definecolor{currentfill}{rgb}{0.000000,0.000000,0.000000}%
\pgfsetfillcolor{currentfill}%
\pgfsetlinewidth{0.602250pt}%
\definecolor{currentstroke}{rgb}{0.000000,0.000000,0.000000}%
\pgfsetstrokecolor{currentstroke}%
\pgfsetdash{}{0pt}%
\pgfsys@defobject{currentmarker}{\pgfqpoint{-0.034722in}{0.000000in}}{\pgfqpoint{-0.000000in}{0.000000in}}{%
\pgfpathmoveto{\pgfqpoint{-0.000000in}{0.000000in}}%
\pgfpathlineto{\pgfqpoint{-0.034722in}{0.000000in}}%
\pgfusepath{stroke,fill}%
}%
\begin{pgfscope}%
\pgfsys@transformshift{0.579373in}{1.086701in}%
\pgfsys@useobject{currentmarker}{}%
\end{pgfscope}%
\end{pgfscope}%
\begin{pgfscope}%
\definecolor{textcolor}{rgb}{0.000000,0.000000,0.000000}%
\pgfsetstrokecolor{textcolor}%
\pgfsetfillcolor{textcolor}%
\pgftext[x=0.298123in, y=1.040894in, left, base]{\color{textcolor}{\rmfamily\fontsize{9.500000}{11.400000}\selectfont\catcode`\^=\active\def^{\ifmmode\sp\else\^{}\fi}\catcode`\%=\active\def
\end{pgfscope}%
\begin{pgfscope}%
\pgfpathrectangle{\pgfqpoint{0.579373in}{0.435316in}}{\pgfqpoint{4.812656in}{1.526683in}}%
\pgfusepath{clip}%
\pgfsetbuttcap%
\pgfsetroundjoin%
\pgfsetlinewidth{0.401500pt}%
\definecolor{currentstroke}{rgb}{0.690196,0.690196,0.690196}%
\pgfsetstrokecolor{currentstroke}%
\pgfsetstrokeopacity{0.500000}%
\pgfsetdash{{0.400000pt}{0.660000pt}}{0.000000pt}%
\pgfpathmoveto{\pgfqpoint{0.579373in}{1.738086in}}%
\pgfpathlineto{\pgfqpoint{5.392029in}{1.738086in}}%
\pgfusepath{stroke}%
\end{pgfscope}%
\begin{pgfscope}%
\pgfsetbuttcap%
\pgfsetroundjoin%
\definecolor{currentfill}{rgb}{0.000000,0.000000,0.000000}%
\pgfsetfillcolor{currentfill}%
\pgfsetlinewidth{0.602250pt}%
\definecolor{currentstroke}{rgb}{0.000000,0.000000,0.000000}%
\pgfsetstrokecolor{currentstroke}%
\pgfsetdash{}{0pt}%
\pgfsys@defobject{currentmarker}{\pgfqpoint{-0.034722in}{0.000000in}}{\pgfqpoint{-0.000000in}{0.000000in}}{%
\pgfpathmoveto{\pgfqpoint{-0.000000in}{0.000000in}}%
\pgfpathlineto{\pgfqpoint{-0.034722in}{0.000000in}}%
\pgfusepath{stroke,fill}%
}%
\begin{pgfscope}%
\pgfsys@transformshift{0.579373in}{1.738086in}%
\pgfsys@useobject{currentmarker}{}%
\end{pgfscope}%
\end{pgfscope}%
\begin{pgfscope}%
\definecolor{textcolor}{rgb}{0.000000,0.000000,0.000000}%
\pgfsetstrokecolor{textcolor}%
\pgfsetfillcolor{textcolor}%
\pgftext[x=0.232150in, y=1.692279in, left, base]{\color{textcolor}{\rmfamily\fontsize{9.500000}{11.400000}\selectfont\catcode`\^=\active\def^{\ifmmode\sp\else\^{}\fi}\catcode`\%=\active\def
\end{pgfscope}%
\begin{pgfscope}%
\definecolor{textcolor}{rgb}{0.000000,0.000000,0.000000}%
\pgfsetstrokecolor{textcolor}%
\pgfsetfillcolor{textcolor}%
\pgftext[x=0.176595in,y=1.198657in,,bottom,rotate=90.000000]{\color{textcolor}{\rmfamily\fontsize{14.000000}{16.800000}\selectfont\catcode`\^=\active\def^{\ifmmode\sp\else\^{}\fi}\catcode`\%=\active\def
\end{pgfscope}%
\begin{pgfscope}%
\pgfpathrectangle{\pgfqpoint{0.579373in}{0.435316in}}{\pgfqpoint{4.812656in}{1.526683in}}%
\pgfusepath{clip}%
\pgfsetrectcap%
\pgfsetroundjoin%
\pgfsetlinewidth{1.806750pt}%
\definecolor{currentstroke}{rgb}{0.843137,0.188235,0.152941}%
\pgfsetstrokecolor{currentstroke}%
\pgfsetstrokeopacity{0.850000}%
\pgfsetdash{}{0pt}%
\pgfpathmoveto{\pgfqpoint{0.669329in}{1.696394in}}%
\pgfpathlineto{\pgfqpoint{0.714307in}{1.732997in}}%
\pgfpathlineto{\pgfqpoint{0.759285in}{1.732997in}}%
\pgfpathlineto{\pgfqpoint{0.804263in}{1.732997in}}%
\pgfpathlineto{\pgfqpoint{0.849241in}{1.715376in}}%
\pgfpathlineto{\pgfqpoint{0.894219in}{1.732997in}}%
\pgfpathlineto{\pgfqpoint{0.939197in}{1.732997in}}%
\pgfpathlineto{\pgfqpoint{0.984176in}{1.732997in}}%
\pgfpathlineto{\pgfqpoint{1.029154in}{1.732997in}}%
\pgfpathlineto{\pgfqpoint{1.074132in}{1.732997in}}%
\pgfpathlineto{\pgfqpoint{1.119110in}{1.732997in}}%
\pgfpathlineto{\pgfqpoint{1.164088in}{1.725223in}}%
\pgfpathlineto{\pgfqpoint{1.209066in}{1.732997in}}%
\pgfpathlineto{\pgfqpoint{1.254044in}{1.732997in}}%
\pgfpathlineto{\pgfqpoint{1.299022in}{1.732997in}}%
\pgfpathlineto{\pgfqpoint{1.344000in}{1.685237in}}%
\pgfpathlineto{\pgfqpoint{1.388978in}{1.720860in}}%
\pgfpathlineto{\pgfqpoint{1.433956in}{1.732997in}}%
\pgfpathlineto{\pgfqpoint{1.478935in}{1.732997in}}%
\pgfpathlineto{\pgfqpoint{1.523913in}{1.732997in}}%
\pgfpathlineto{\pgfqpoint{1.568891in}{1.732997in}}%
\pgfpathlineto{\pgfqpoint{1.613869in}{1.732997in}}%
\pgfpathlineto{\pgfqpoint{1.658847in}{1.732997in}}%
\pgfpathlineto{\pgfqpoint{1.703825in}{1.732997in}}%
\pgfpathlineto{\pgfqpoint{1.748803in}{1.732997in}}%
\pgfpathlineto{\pgfqpoint{1.793781in}{1.687400in}}%
\pgfpathlineto{\pgfqpoint{1.838759in}{1.732997in}}%
\pgfpathlineto{\pgfqpoint{1.883737in}{1.706165in}}%
\pgfpathlineto{\pgfqpoint{1.928716in}{1.689384in}}%
\pgfpathlineto{\pgfqpoint{1.973694in}{1.671917in}}%
\pgfpathlineto{\pgfqpoint{2.018672in}{1.687947in}}%
\pgfpathlineto{\pgfqpoint{2.063650in}{1.719473in}}%
\pgfpathlineto{\pgfqpoint{2.108628in}{1.708061in}}%
\pgfpathlineto{\pgfqpoint{2.153606in}{1.666026in}}%
\pgfpathlineto{\pgfqpoint{2.198584in}{1.676827in}}%
\pgfpathlineto{\pgfqpoint{2.243562in}{1.732997in}}%
\pgfpathlineto{\pgfqpoint{2.288540in}{1.732997in}}%
\pgfpathlineto{\pgfqpoint{2.333518in}{1.710872in}}%
\pgfpathlineto{\pgfqpoint{2.378496in}{1.709282in}}%
\pgfpathlineto{\pgfqpoint{2.423475in}{1.732997in}}%
\pgfpathlineto{\pgfqpoint{2.468453in}{1.723875in}}%
\pgfpathlineto{\pgfqpoint{2.513431in}{1.723875in}}%
\pgfpathlineto{\pgfqpoint{2.558409in}{1.723875in}}%
\pgfpathlineto{\pgfqpoint{2.603387in}{1.694957in}}%
\pgfpathlineto{\pgfqpoint{2.648365in}{1.694957in}}%
\pgfpathlineto{\pgfqpoint{2.693343in}{1.645085in}}%
\pgfpathlineto{\pgfqpoint{2.738321in}{1.645085in}}%
\pgfpathlineto{\pgfqpoint{2.783299in}{1.620162in}}%
\pgfpathlineto{\pgfqpoint{2.828277in}{1.620162in}}%
\pgfpathlineto{\pgfqpoint{2.873256in}{1.620162in}}%
\pgfpathlineto{\pgfqpoint{2.918234in}{1.620162in}}%
\pgfpathlineto{\pgfqpoint{2.963212in}{1.554973in}}%
\pgfpathlineto{\pgfqpoint{3.008190in}{1.487493in}}%
\pgfpathlineto{\pgfqpoint{3.053168in}{1.487493in}}%
\pgfpathlineto{\pgfqpoint{3.098146in}{1.487493in}}%
\pgfpathlineto{\pgfqpoint{3.143124in}{1.487493in}}%
\pgfpathlineto{\pgfqpoint{3.188102in}{1.487493in}}%
\pgfpathlineto{\pgfqpoint{3.233080in}{1.487493in}}%
\pgfpathlineto{\pgfqpoint{3.278058in}{1.442596in}}%
\pgfpathlineto{\pgfqpoint{3.323036in}{1.423144in}}%
\pgfpathlineto{\pgfqpoint{3.368015in}{1.386541in}}%
\pgfpathlineto{\pgfqpoint{3.412993in}{1.386541in}}%
\pgfpathlineto{\pgfqpoint{3.457971in}{1.386541in}}%
\pgfpathlineto{\pgfqpoint{3.502949in}{1.386541in}}%
\pgfpathlineto{\pgfqpoint{3.547927in}{1.348094in}}%
\pgfpathlineto{\pgfqpoint{3.592905in}{1.348094in}}%
\pgfpathlineto{\pgfqpoint{3.637883in}{1.348094in}}%
\pgfpathlineto{\pgfqpoint{3.682861in}{1.323464in}}%
\pgfpathlineto{\pgfqpoint{3.727839in}{1.323464in}}%
\pgfpathlineto{\pgfqpoint{3.772817in}{1.323464in}}%
\pgfpathlineto{\pgfqpoint{3.817796in}{1.323464in}}%
\pgfpathlineto{\pgfqpoint{3.862774in}{1.319469in}}%
\pgfpathlineto{\pgfqpoint{3.907752in}{1.270437in}}%
\pgfpathlineto{\pgfqpoint{3.952730in}{1.214688in}}%
\pgfpathlineto{\pgfqpoint{3.997708in}{1.198657in}}%
\pgfpathlineto{\pgfqpoint{4.042686in}{1.198657in}}%
\pgfpathlineto{\pgfqpoint{4.087664in}{1.198657in}}%
\pgfpathlineto{\pgfqpoint{4.132642in}{1.198657in}}%
\pgfpathlineto{\pgfqpoint{4.177620in}{1.198657in}}%
\pgfpathlineto{\pgfqpoint{4.222598in}{1.198657in}}%
\pgfpathlineto{\pgfqpoint{4.267576in}{1.150923in}}%
\pgfpathlineto{\pgfqpoint{4.312555in}{1.116573in}}%
\pgfpathlineto{\pgfqpoint{4.357533in}{1.102629in}}%
\pgfpathlineto{\pgfqpoint{4.402511in}{1.102629in}}%
\pgfpathlineto{\pgfqpoint{4.447489in}{1.102629in}}%
\pgfpathlineto{\pgfqpoint{4.492467in}{1.102629in}}%
\pgfpathlineto{\pgfqpoint{4.537445in}{1.100555in}}%
\pgfpathlineto{\pgfqpoint{4.582423in}{1.100555in}}%
\pgfpathlineto{\pgfqpoint{4.627401in}{1.100555in}}%
\pgfpathlineto{\pgfqpoint{4.672379in}{1.100555in}}%
\pgfpathlineto{\pgfqpoint{4.717357in}{1.100555in}}%
\pgfpathlineto{\pgfqpoint{4.762336in}{1.100555in}}%
\pgfpathlineto{\pgfqpoint{4.807314in}{1.100555in}}%
\pgfpathlineto{\pgfqpoint{4.852292in}{1.100555in}}%
\pgfpathlineto{\pgfqpoint{4.897270in}{1.100555in}}%
\pgfpathlineto{\pgfqpoint{4.942248in}{1.090657in}}%
\pgfpathlineto{\pgfqpoint{4.987226in}{1.071434in}}%
\pgfpathlineto{\pgfqpoint{5.032204in}{1.071434in}}%
\pgfpathlineto{\pgfqpoint{5.077182in}{1.071434in}}%
\pgfpathlineto{\pgfqpoint{5.122160in}{1.071434in}}%
\pgfpathlineto{\pgfqpoint{5.167138in}{1.071434in}}%
\pgfusepath{stroke}%
\end{pgfscope}%
\begin{pgfscope}%
\pgfpathrectangle{\pgfqpoint{0.579373in}{0.435316in}}{\pgfqpoint{4.812656in}{1.526683in}}%
\pgfusepath{clip}%
\pgfsetrectcap%
\pgfsetroundjoin%
\pgfsetlinewidth{1.806750pt}%
\definecolor{currentstroke}{rgb}{0.101961,0.596078,0.313725}%
\pgfsetstrokecolor{currentstroke}%
\pgfsetstrokeopacity{0.850000}%
\pgfsetdash{}{0pt}%
\pgfpathmoveto{\pgfqpoint{0.669329in}{1.363603in}}%
\pgfpathlineto{\pgfqpoint{0.714307in}{1.363603in}}%
\pgfpathlineto{\pgfqpoint{0.759285in}{1.298579in}}%
\pgfpathlineto{\pgfqpoint{0.804263in}{1.197423in}}%
\pgfpathlineto{\pgfqpoint{0.849241in}{1.180833in}}%
\pgfpathlineto{\pgfqpoint{0.894219in}{1.306505in}}%
\pgfpathlineto{\pgfqpoint{0.939197in}{1.278134in}}%
\pgfpathlineto{\pgfqpoint{0.984176in}{1.278134in}}%
\pgfpathlineto{\pgfqpoint{1.029154in}{1.305894in}}%
\pgfpathlineto{\pgfqpoint{1.074132in}{1.273389in}}%
\pgfpathlineto{\pgfqpoint{1.119110in}{1.232321in}}%
\pgfpathlineto{\pgfqpoint{1.164088in}{1.120135in}}%
\pgfpathlineto{\pgfqpoint{1.209066in}{1.113354in}}%
\pgfpathlineto{\pgfqpoint{1.254044in}{1.265246in}}%
\pgfpathlineto{\pgfqpoint{1.299022in}{1.265246in}}%
\pgfpathlineto{\pgfqpoint{1.344000in}{1.265246in}}%
\pgfpathlineto{\pgfqpoint{1.388978in}{1.377050in}}%
\pgfpathlineto{\pgfqpoint{1.433956in}{1.289711in}}%
\pgfpathlineto{\pgfqpoint{1.478935in}{1.311696in}}%
\pgfpathlineto{\pgfqpoint{1.523913in}{1.393081in}}%
\pgfpathlineto{\pgfqpoint{1.568891in}{1.393081in}}%
\pgfpathlineto{\pgfqpoint{1.613869in}{1.392292in}}%
\pgfpathlineto{\pgfqpoint{1.658847in}{1.380562in}}%
\pgfpathlineto{\pgfqpoint{1.703825in}{1.380562in}}%
\pgfpathlineto{\pgfqpoint{1.748803in}{1.413017in}}%
\pgfpathlineto{\pgfqpoint{1.793781in}{1.397902in}}%
\pgfpathlineto{\pgfqpoint{1.838759in}{1.384213in}}%
\pgfpathlineto{\pgfqpoint{1.883737in}{1.407877in}}%
\pgfpathlineto{\pgfqpoint{1.928716in}{1.459237in}}%
\pgfpathlineto{\pgfqpoint{1.973694in}{1.478549in}}%
\pgfpathlineto{\pgfqpoint{2.018672in}{1.475929in}}%
\pgfpathlineto{\pgfqpoint{2.063650in}{1.475929in}}%
\pgfpathlineto{\pgfqpoint{2.108628in}{1.396706in}}%
\pgfpathlineto{\pgfqpoint{2.153606in}{1.396706in}}%
\pgfpathlineto{\pgfqpoint{2.198584in}{1.440230in}}%
\pgfpathlineto{\pgfqpoint{2.243562in}{1.440230in}}%
\pgfpathlineto{\pgfqpoint{2.288540in}{1.418513in}}%
\pgfpathlineto{\pgfqpoint{2.333518in}{1.411986in}}%
\pgfpathlineto{\pgfqpoint{2.378496in}{1.408029in}}%
\pgfpathlineto{\pgfqpoint{2.423475in}{1.408029in}}%
\pgfpathlineto{\pgfqpoint{2.468453in}{1.337916in}}%
\pgfpathlineto{\pgfqpoint{2.513431in}{1.376732in}}%
\pgfpathlineto{\pgfqpoint{2.558409in}{1.376732in}}%
\pgfpathlineto{\pgfqpoint{2.603387in}{1.477214in}}%
\pgfpathlineto{\pgfqpoint{2.648365in}{1.385524in}}%
\pgfpathlineto{\pgfqpoint{2.693343in}{1.478549in}}%
\pgfpathlineto{\pgfqpoint{2.738321in}{1.478549in}}%
\pgfpathlineto{\pgfqpoint{2.783299in}{1.478549in}}%
\pgfpathlineto{\pgfqpoint{2.828277in}{1.418564in}}%
\pgfpathlineto{\pgfqpoint{2.873256in}{1.475191in}}%
\pgfpathlineto{\pgfqpoint{2.918234in}{1.455827in}}%
\pgfpathlineto{\pgfqpoint{2.963212in}{1.470534in}}%
\pgfpathlineto{\pgfqpoint{3.008190in}{1.454644in}}%
\pgfpathlineto{\pgfqpoint{3.053168in}{1.448716in}}%
\pgfpathlineto{\pgfqpoint{3.098146in}{1.456502in}}%
\pgfpathlineto{\pgfqpoint{3.143124in}{1.478549in}}%
\pgfpathlineto{\pgfqpoint{3.188102in}{1.389137in}}%
\pgfpathlineto{\pgfqpoint{3.233080in}{1.370995in}}%
\pgfpathlineto{\pgfqpoint{3.278058in}{1.348858in}}%
\pgfpathlineto{\pgfqpoint{3.323036in}{1.449428in}}%
\pgfpathlineto{\pgfqpoint{3.368015in}{1.399607in}}%
\pgfpathlineto{\pgfqpoint{3.412993in}{1.432151in}}%
\pgfpathlineto{\pgfqpoint{3.457971in}{1.374417in}}%
\pgfpathlineto{\pgfqpoint{3.502949in}{1.368768in}}%
\pgfpathlineto{\pgfqpoint{3.547927in}{1.337700in}}%
\pgfpathlineto{\pgfqpoint{3.592905in}{1.337700in}}%
\pgfpathlineto{\pgfqpoint{3.637883in}{1.312675in}}%
\pgfpathlineto{\pgfqpoint{3.682861in}{1.290169in}}%
\pgfpathlineto{\pgfqpoint{3.727839in}{1.288974in}}%
\pgfpathlineto{\pgfqpoint{3.772817in}{1.281887in}}%
\pgfpathlineto{\pgfqpoint{3.817796in}{1.167348in}}%
\pgfpathlineto{\pgfqpoint{3.862774in}{1.167348in}}%
\pgfpathlineto{\pgfqpoint{3.907752in}{1.144079in}}%
\pgfpathlineto{\pgfqpoint{3.952730in}{1.144079in}}%
\pgfpathlineto{\pgfqpoint{3.997708in}{1.131331in}}%
\pgfpathlineto{\pgfqpoint{4.042686in}{1.126687in}}%
\pgfpathlineto{\pgfqpoint{4.087664in}{1.100962in}}%
\pgfpathlineto{\pgfqpoint{4.132642in}{1.100962in}}%
\pgfpathlineto{\pgfqpoint{4.177620in}{1.074309in}}%
\pgfpathlineto{\pgfqpoint{4.222598in}{1.074309in}}%
\pgfpathlineto{\pgfqpoint{4.267576in}{1.019349in}}%
\pgfpathlineto{\pgfqpoint{4.312555in}{1.002491in}}%
\pgfpathlineto{\pgfqpoint{4.357533in}{0.981347in}}%
\pgfpathlineto{\pgfqpoint{4.402511in}{0.943358in}}%
\pgfpathlineto{\pgfqpoint{4.447489in}{0.939465in}}%
\pgfpathlineto{\pgfqpoint{4.492467in}{0.939465in}}%
\pgfpathlineto{\pgfqpoint{4.537445in}{0.920419in}}%
\pgfpathlineto{\pgfqpoint{4.582423in}{0.912010in}}%
\pgfpathlineto{\pgfqpoint{4.627401in}{0.912010in}}%
\pgfpathlineto{\pgfqpoint{4.672379in}{0.902494in}}%
\pgfpathlineto{\pgfqpoint{4.717357in}{0.902494in}}%
\pgfpathlineto{\pgfqpoint{4.762336in}{0.902494in}}%
\pgfpathlineto{\pgfqpoint{4.807314in}{0.819595in}}%
\pgfpathlineto{\pgfqpoint{4.852292in}{0.819595in}}%
\pgfpathlineto{\pgfqpoint{4.897270in}{0.749622in}}%
\pgfpathlineto{\pgfqpoint{4.942248in}{0.749622in}}%
\pgfpathlineto{\pgfqpoint{4.987226in}{0.749622in}}%
\pgfpathlineto{\pgfqpoint{5.032204in}{0.743884in}}%
\pgfpathlineto{\pgfqpoint{5.077182in}{0.743884in}}%
\pgfpathlineto{\pgfqpoint{5.122160in}{0.740652in}}%
\pgfpathlineto{\pgfqpoint{5.167138in}{0.740652in}}%
\pgfusepath{stroke}%
\end{pgfscope}%
\begin{pgfscope}%
\pgfsetrectcap%
\pgfsetmiterjoin%
\pgfsetlinewidth{0.602250pt}%
\definecolor{currentstroke}{rgb}{0.000000,0.000000,0.000000}%
\pgfsetstrokecolor{currentstroke}%
\pgfsetdash{}{0pt}%
\pgfpathmoveto{\pgfqpoint{0.579373in}{0.435316in}}%
\pgfpathlineto{\pgfqpoint{0.579373in}{1.961999in}}%
\pgfusepath{stroke}%
\end{pgfscope}%
\begin{pgfscope}%
\pgfsetrectcap%
\pgfsetmiterjoin%
\pgfsetlinewidth{0.602250pt}%
\definecolor{currentstroke}{rgb}{0.000000,0.000000,0.000000}%
\pgfsetstrokecolor{currentstroke}%
\pgfsetdash{}{0pt}%
\pgfpathmoveto{\pgfqpoint{0.579373in}{0.435316in}}%
\pgfpathlineto{\pgfqpoint{5.392029in}{0.435316in}}%
\pgfusepath{stroke}%
\end{pgfscope}%
\begin{pgfscope}%
\pgfsetrectcap%
\pgfsetroundjoin%
\pgfsetlinewidth{1.806750pt}%
\definecolor{currentstroke}{rgb}{0.843137,0.188235,0.152941}%
\pgfsetstrokecolor{currentstroke}%
\pgfsetstrokeopacity{0.850000}%
\pgfsetdash{}{0pt}%
\pgfpathmoveto{\pgfqpoint{0.797955in}{2.102405in}}%
\pgfpathlineto{\pgfqpoint{0.903510in}{2.102405in}}%
\pgfpathlineto{\pgfqpoint{1.009066in}{2.102405in}}%
\pgfusepath{stroke}%
\end{pgfscope}%
\begin{pgfscope}%
\definecolor{textcolor}{rgb}{0.000000,0.000000,0.000000}%
\pgfsetstrokecolor{textcolor}%
\pgfsetfillcolor{textcolor}%
\pgftext[x=1.114622in,y=2.056225in,left,base]{\color{textcolor}{\rmfamily\fontsize{9.500000}{11.400000}\selectfont\catcode`\^=\active\def^{\ifmmode\sp\else\^{}\fi}\catcode`\%=\active\def
\end{pgfscope}%
\begin{pgfscope}%
\pgfsetrectcap%
\pgfsetroundjoin%
\pgfsetlinewidth{1.806750pt}%
\definecolor{currentstroke}{rgb}{0.101961,0.596078,0.313725}%
\pgfsetstrokecolor{currentstroke}%
\pgfsetstrokeopacity{0.850000}%
\pgfsetdash{}{0pt}%
\pgfpathmoveto{\pgfqpoint{2.899840in}{2.102405in}}%
\pgfpathlineto{\pgfqpoint{3.005396in}{2.102405in}}%
\pgfpathlineto{\pgfqpoint{3.110951in}{2.102405in}}%
\pgfusepath{stroke}%
\end{pgfscope}%
\begin{pgfscope}%
\definecolor{textcolor}{rgb}{0.000000,0.000000,0.000000}%
\pgfsetstrokecolor{textcolor}%
\pgfsetfillcolor{textcolor}%
\pgftext[x=3.216507in,y=2.056225in,left,base]{\color{textcolor}{\rmfamily\fontsize{9.500000}{11.400000}\selectfont\catcode`\^=\active\def^{\ifmmode\sp\else\^{}\fi}\catcode`\%=\active\def
\end{pgfscope}%
\end{pgfpicture}%
\makeatother%
\endgroup%